\pdfoutput=1
\documentclass[final,5p,times,twocolumn]{elsarticle}

\usepackage[T1]{fontenc}
\usepackage[utf8]{inputenc}
\usepackage{amsmath,amssymb,amsfonts,bm}
\usepackage{booktabs}
\usepackage{threeparttable}
\usepackage{multirow}
\usepackage{graphicx}
\usepackage{xcolor}
\usepackage{lineno}
\usepackage{dblfloatfix}
\usepackage{placeins}
\usepackage[colorlinks=true,linkcolor=blue!65!black,citecolor=blue!65!black,urlcolor=blue!65!black]{hyperref}

\biboptions{sort&compress}
\journal{Biomedical Signal Processing and Control}
\begin{document}

\begin{frontmatter}

\title{From State Frames to Event Intervals: Anchor-Free 1D and 2D Heart Sound Localization with Partial-Span Auditing, Edge Trade-Offs, and Exploratory Systolic Murmur Probing}

\author[aff1]{Aolin Zhou}
\ead{250091zhoual@stu.nfu.edu.cn}

\author[aff1]{Hanyu Deng\corref{cor1}}
\ead{denghy@nfu.edu.cn}
\cortext[cor1]{Corresponding author.}

\affiliation[aff1]{organization={School of Engineering, Guangzhou Nanfang College},
            postcode={510970},
            state={Guangdong},
            country={China}}

\begin{abstract}
Portable stethoscopes in community screening record standalone phonocardiogram (PCG) audio without synchronized electrocardiograms. Automated analysis therefore requires direct localization of first and second heart sounds (S1 and S2) to separate weak systolic murmurs from valve closures. Frame-wise segmentation scores discrete time bins independently and loses boundary precision at strict intersection-over-union ($\text{IoU} \ge 0.75$). In addition, partial-span annotations in clinical archives distort full-recording evaluation. Here we formulate heart sound localization as single-stage, anchor-free continuous interval regression across phase-aligned log-Mel spectrograms (2D-MelRes-YOLO) and raw waveforms (YOLO-1D), paired with an exploratory systolic multiple instance learning probe (MurmurMIL). On subject-disjoint CirCor strict-union windows, 2D-MelRes-YOLO and YOLO-1D-Res achieve $\text{mAP}@0.75$ scores of $0.6449$ and $0.6322$. Both models outperform weighted, unweighted, and boundary-calibrated 2D segmentation ($p < 0.001$) primarily by regressing geometric interval midpoints instead of skewed envelope peaks. Simulated partial-span masking on PhysioNet/CinC 2016 confirms that $93.7\%\text{--}95.8\%$ of detections in unannotated intervals reflect genuine hidden heartbeats. In zero-shot cross-center testing, 2D-MelRes-YOLO transfers more reliably across unfamiliar stethoscopes ($\text{mAP}@0.75 = 0.6303$). By contrast, native 1D detection reduces multiply--accumulate operations by $7.91\times$, speeds single-core Jetson Orin ARM inference by $5.80\times$, cuts intrinsic tensor memory by $4.24\times$, and supports systolic murmur probing at $0.8788$ AUC.
\end{abstract}


\end{frontmatter}


\section{Introduction}
\label{sec:introduction}

Congenital and valvular heart diseases remain major causes of preventable cardiovascular morbidity worldwide. This burden is especially acute in pediatric and primary-care clinics where transthoracic echocardiography is scarce~\cite{oliveira2022circor,reyna2023physionet}. Portable electronic stethoscopes offer an accessible screening front line by capturing digital phonocardiogram (PCG) waveforms for computer-aided auscultation~\cite{liu2016open,eneriz2024fpga,ma2024edge}. Within a screening pipeline, accurate onset and offset localization of the first heart sound (S1, mitral and tricuspid valve closure) and second heart sound (S2, aortic and pulmonic valve closure) serves two goals. It establishes beat-to-beat systolic and diastolic timing, and it separates weak pathological systolic murmurs from high-energy valve transients~\cite{schmidt2010hsmm,springer2016lrhsmm,mcdonald2024parallel}. Unlike hospital bedside monitors that co-record synchronized electrocardiograms (ECGs)~\cite{kazemnejad2024simultaneous}, community campaigns collect standalone PCG audio alone. Examples include the 3,163-recording CirCor DigiScope pediatric corpus~\cite{oliveira2022circor} and most subsets of the multi-center PhysioNet/Computing in Cardiology (CinC) 2016 archive~\cite{liu2016open}. Practical detectors must therefore run cold-start without electrophysiological timing markers or manual beat initialization at test time.

\begin{figure*}[!t]
\centering
\includegraphics[width=\textwidth]{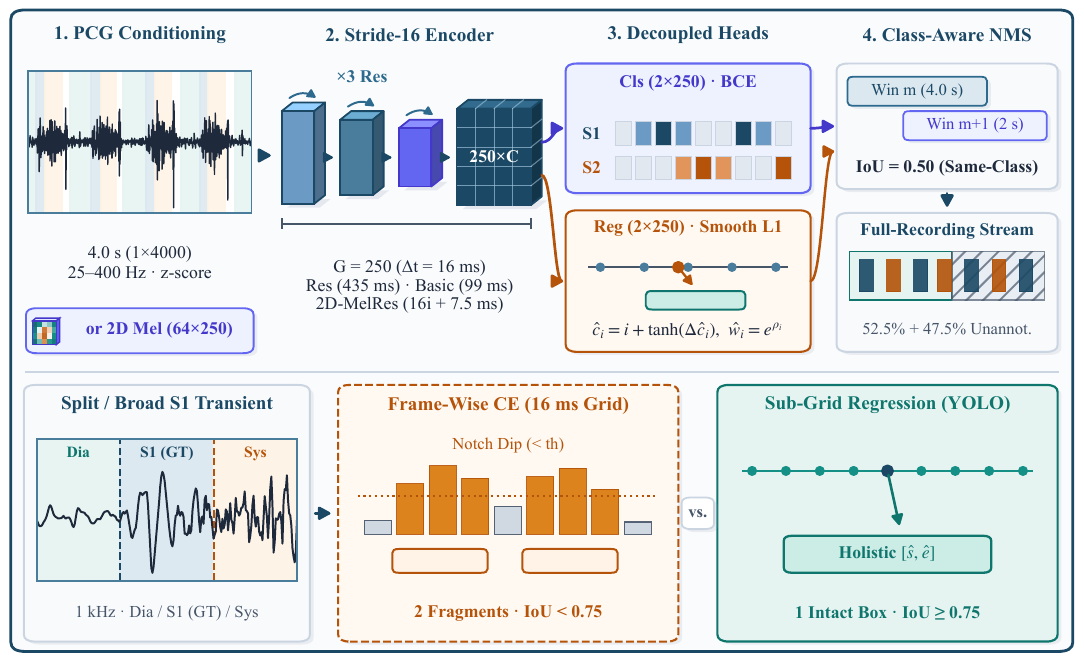}
\caption{Overview of the anchor-free continuous heart sound interval localization framework and sub-grid boundary regression mechanism. \textbf{Top pipeline (Stages 1--4):} A 4.0~s bandpass-filtered, recording-standardized PCG window at 1~kHz ($1\times 4000$, or phase-aligned $64\times 250$ 2D log-Mel spectrogram) passes through a four-stage stride-16 encoder ($G=250$, $\Delta t=16\text{ ms}$; YOLO-1D-Res $435\text{ ms}$ RF, YOLO-1D-Basic $99\text{ ms}$ RF, or symmetric-padded 2D-MelRes with frame centers at $16i+7.5\text{ ms}$) into decoupled BCE classification and Smooth L1 continuous center--duration regression ($\hat{c}_i = i + \tanh(\Delta\hat{c}_i)$, $\hat{w}_i = e^{\rho_i}$) heads, followed by same-class 1D NMS ($\text{IoU}=0.50$) yielding continuous $[\hat{s},\hat{e}]$ beat streams across both annotated ($52.5\%$) and unannotated ($47.5\%$) recording intervals. \textbf{Bottom mechanism comparison:} On a real 1~kHz split/broad S1 transient with phase-colored diastole (Dia), clinician GT S1, and systole (Sys) backgrounds, discrete 16~ms frame-wise CE drops below threshold mid-transient into two fragments ($\text{IoU}<0.75$), whereas continuous sub-grid regression outputs a single intact $[\hat{s},\hat{e}]$ interval ($\text{IoU}\ge 0.75$).}
\label{fig:architecture}
\end{figure*}

Most deep learning methods for heart sound segmentation treat S1 and S2 localization as sample-wise or frame-wise state classification. These models rely on connected-component thresholding or hidden semi-Markov models (HSMMs) to group frames into discrete acoustic events~\cite{schmidt2010hsmm,springer2016lrhsmm,messner2018event,oliveira2019adaptive,renna2019deep,fernando2020bilstm,arjoune2024shannon,alquran2025comparative}. Per-frame scoring performs well under generous midpoint tolerances of $\pm 60$ to $\pm 100\text{ ms}$, but it struggles under strict interval overlap ($\text{IoU} \ge 0.75$). Upweighting foreground classes stretches predicted segments into low-energy transition tails. Conversely, unweighted cross-entropy reduces recall and centers probability peaks on asymmetric envelope maxima instead of geometric midpoints, while discrete frame grids quantize boundaries. Semi-Markov duration priors also require per-recording heart-rate estimation and degrade under ectopic rhythms or strong in-band noise~\cite{springer2016lrhsmm,oliveira2019adaptive}. Several recent studies sharpen boundaries, yet each introduces operational constraints absent in cold-start screening. TopSeg~\cite{zhang2026topseg} pairs persistent-homology features with convex post-processing under a $60\text{ ms}$ tolerance. Somarathne et al.~\cite{somarathne2026dual} regress S1 and S2 transitions using simultaneous 1~kHz ECG waveforms and extracted R-peak and T-wave fiducials. Huo et al.~\cite{huo2026online} track heart sounds online, but require manual ground-truth boxes for the first two S1 and first two S2 beats in every test recording. Single-stage anchor-free detectors in vision and neurophysiology, such as FCOS~\cite{tian2019fcos}, ActionFormer~\cite{zhang2022actionformer}, sleep micro-event detectors~\cite{chambon2019dosed}, ECG beat detectors~\cite{ang2024yolov8ecg,yan2026ecgyolo}, and sleep apnea detectors~\cite{elmi2026apneatime}, directly regress continuous intervals. Even so, how anchor-free regression behaves across 1D waveforms and 2D spectrograms relative to calibrated frame segmentation remains untested for sub-$150\text{ ms}$ heart sounds.

Moving from clean benchmark clips to clinical deployment exposes three practical issues. First, in the CirCor DigiScope repository~\cite{oliveira2022circor}, cardiac physiologists labeled S1 and S2 boundaries mostly within one contiguous segment per recording. As a deduplicated non-zero union, labels cover $52.50\%$ of total corpus duration and leave $47.50\%$ unannotated; the cohort also contains 70 repeat-visit subject pairs across campaigns. Earlier studies worked around partial annotations by reporting sensitivity without false-positive penalties~\cite{arjoune2024shannon}, cropping pre-annotated clips~\cite{eneriz2024fpga,alquran2025comparative,zhang2026topseg}, masking unlabeled frames during training~\cite{mcdonald2024parallel}, or slicing test cycles using expert boundaries in murmur classifiers~\cite{wu2024quality,althaph2025explainable,lin2026pahnet}. Second, 1D waveform encoders and 2D spectrogram detectors carry distinct inductive biases across unfamiliar stethoscopes, slow heart rates, and memory-limited edge hardware. Third, while weakly supervised multiple instance learning (MIL)~\cite{ilse2018attention,rohr2024mil} and phase-aligned classifiers~\cite{lin2026pahnet} link murmur screening to cardiac phases, the boundary precision needed downstream remains unquantified. In particular, vulnerability to phase shifts, missed beats, and false-positive intervals has not been measured under strict cross-stage subject isolation.

In this work, we evaluate cold-start, anchor-free interval regression across native 1D waveforms (YOLO-1D-Basic, YOLO-1D-Plain, and YOLO-1D-Res) and phase-aligned 2D log-Mel spectrograms (2D-MelRes-YOLO). We then pass predicted systolic intervals into a lightweight 115.5K-parameter attention MIL probe (MurmurMIL), as shown in Figs.~\ref{fig:architecture} and~\ref{fig:murmur_mil}. Using a cross-stage subject-disjoint CirCor split, retrospective visit splits, and zero-shot external multi-center recordings, our contributions are fourfold:
\begin{itemize}
    \item We cast standalone heart sound localization as single-stage continuous interval regression on 2D spectrograms and 1D waveforms, outperforming weighted, unweighted, and boundary-calibrated segmentation at strict overlap by regressing geometric interval midpoints.
    \item We resolve partial-annotation confounding in CirCor using strict gap-free evaluation windows and controlled label-masking simulations on PhysioNet/CinC 2016, confirming that $93.7\%\text{--}95.8\%$ of detections in unannotated intervals represent genuine hidden heartbeats.
    \item Zero-shot multi-center tests on PhysioNet/CinC 2016 and profiling on a desktop GPU and Jetson Orin Nano Super quantify a clear deployment trade-off: 2D spectrograms preserve cross-sensor generalization, while 1D waveforms reduce compute, latency, and memory.
    \item Pairing localized systolic intervals with a lightweight MIL murmur probe and parametric boundary perturbations demonstrates resilience to sub-grid random jitter, balanced by sharp sensitivity to systematic phase shifts and false non-systolic proposals.
\end{itemize}

The remainder of this article reviews related literature in Section~\ref{sec:related_work} and details the detectors, cohorts, and probing protocols in Section~\ref{sec:methodology}. Section~\ref{sec:experiments} reports localization, cross-center transfer, edge profiling, and murmur sensitivity results. Section~\ref{sec:discussion} examines physical mechanisms and clinical trade-offs, and Section~\ref{sec:conclusion} summarizes our conclusions.

\section{Related work}
\label{sec:related_work}

\subsection{Heart sound segmentation from Markovian envelograms to transition regression}
\label{subsec:rw_segmentation}

Classical heart sound segmentation extracts low-rate acoustic envelopes from homomorphic, Hilbert, Shannon, wavelet, or power spectral density transforms~\cite{schmidt2010hsmm,springer2016lrhsmm,arjoune2024shannon}. Heuristic peak rules or duration-dependent Markov models then infer the four-state sequence $\text{S1} \to \text{systole} \to \text{S2} \to \text{diastole}$~\cite{schmidt2010hsmm}. Springer et al.~\cite{springer2016lrhsmm} combined six-channel envelopes with logistic-regression state emissions and autocorrelation heart-rate estimation to scale Gaussian duration priors in extended Viterbi decoding~\cite{liu2016open}. Oliveira et al.~\cite{oliveira2019adaptive} relaxed those static priors through adaptive duration updates. Later deep learning methods replaced linear emissions with bidirectional recurrent networks~\cite{messner2018event}, 1D U-Nets over $50\text{ Hz}$ four-channel envelopes~\cite{renna2019deep}, attention Bi-LSTMs over Mel-frequency cepstral coefficients on random recording splits~\cite{fernando2020bilstm}, recurrent U-Net and DeepLabV3+ architectures~\cite{alquran2025comparative}, and fixed-point 1D U-Nets on field-programmable gate arrays~\cite{eneriz2024fpga}. Recently, TopSeg~\cite{zhang2026topseg} fed multi-scale persistent-homology features from time-delay waveform embeddings into a temporal convolutional network, adding convex proximal-gradient post-processing to reach $85.3\%$ cross-dataset four-state macro-$F_1$ on CirCor at a $60\text{ ms}$ tolerance. Because these decoders optimize per-frame cross-entropy rather than event-level IoU and score under $\pm 60$ to $\pm 100\text{ ms}$ tolerances, systematic onset and offset bias often remains hidden.

Two recent studies targeted explicit boundary regression, yet both rely on test-time inputs unavailable in standalone screening. Somarathne et al.~\cite{somarathne2026dual} trained a 1.5M-parameter dual classifier--regressor on $400\text{ ms}$ windows at $10\text{ ms}$ stride, reaching $0.98$ midpoint sensitivity and positive predictive value at $\pm 60\text{ ms}$ and $11.11\text{ ms}$ transition mean absolute error (MAE). However, evaluation was restricted to 376 Subset~A recordings from PhysioNet/CinC 2016 possessing synchronous 1~kHz ECG waveforms and pre-extracted R-peak and T-wave Gaussian channels. Online tracking by Huo et al.~\cite{huo2026online} paired extreme-point center detection with Kalman and correlation filters, but needed manual ground-truth boxes for the first two S1 and first two S2 beats in every test recording at $\pm 100\text{ ms}$ tolerance. A cold-start, PCG-only interval regressor evaluated under strict $\text{IoU} \ge 0.75$ across 1D and 2D representations has remained lacking.

\begin{table*}[!t]
\centering
\begin{threeparttable}
\caption{Comparison of representative heart sound segmentation, boundary localization, and weakly supervised murmur screening studies (2010--2026).}
\label{tab:literature_comparison}
\scriptsize
\setlength{\tabcolsep}{1.1pt}
\renewcommand{\arraystretch}{1.15}
\begin{tabular*}{\textwidth}{@{\extracolsep{\fill}}llllcclll@{}}
\toprule
Study & Venue & Cohort & Frontend & Paradigm & PCG-Only\tnote{a} & Boundary Metric & Partial Span\tnote{b} & Downstream \\
\midrule
Schmidt et al.~\cite{schmidt2010hsmm} & \textit{Physiol.\ Meas.} & PCG (113 adults) & Homomorph.\ env. & Duration HMM & \checkmark & $\pm 100\text{ ms}$ $F_1$ & N/A & None \\
Springer et al.~\cite{springer2016lrhsmm} & \textit{IEEE TBME} & PCG (multi-site) & 4-ch env.\ ($50\text{ Hz}$) & Frame LR+HSMM & \checkmark & $\pm 100\text{ ms}$ $F_1$ & --- & None \\
Renna et al.~\cite{renna2019deep} & \textit{IEEE JBHI} & PCG (CinC16) & 4-ch env.\ ($50\text{ Hz}$) & 1D U-Net+HSMM & \checkmark & $\pm 60\text{ ms}$ Se./PPV & N/A & None \\
En\'{e}riz et al.~\cite{eneriz2024fpga} & \textit{IEEE TIM} & PCG (CirCor) & 4-ch env.\ (fixed) & FPGA 1D U-Net & \checkmark & $\pm 60\text{ ms}$ Acc. & Cropped spans & None \\
McDonald et al.~\cite{mcdonald2024parallel} & \textit{PLOS Digit.\ Hlth.} & PCG (CirCor) & 2D log-spec. & Bi-GRU+4 HSMMs & \checkmark & Murmur only & Masked loss & Coupled; no pert. \\
Rohr et al.~\cite{rohr2024mil} & \textit{PLOS Digit.\ Hlth.} & PCG (CirCor) & 1D / 2D Mel & 30-bin MIL & \checkmark & W.Acc ($0.761$) & SNR snippet & Unsegmented MIL \\
Arjoune et al.~\cite{arjoune2024shannon} & \textit{IEEE Access} & PCG (CirCor) & Shannon env. & Peak rules & \checkmark & Se.\ only ($97.4\%$) & Omits FP/PPV & None \\
Somarathne et al.~\cite{somarathne2026dual} & \textit{IEEE TBME} & \textbf{PCG+Sync.\ ECG}\tnote{c} & PCG + 1 kHz ECG & Cls.--reg.\ pts & $\times$\tnote{c} & $\pm 60\text{ ms}$ / MAE & Not on CirCor & None \\
Zhang et al.~\cite{zhang2026topseg} & \textit{ICASSP} & PCG (CinC$\to$CirCor) & Wave + topology & Frame TCN+opt. & \checkmark & 4-state $F_1$ ($60\text{ ms}$) & Cropped spans & None \\
Huo et al.~\cite{huo2026online} & \textit{Biomed.\ Phys.\ Eng.} & PCG (CirCor, CinC) & 1D norm.\ wave & Kalman+filter & $\times$\tnote{d} & $\pm 100\text{ ms}$ $F_1$ & Cropped spans & None \\
Lin et al.~\cite{lin2026pahnet} & \textit{MICCAI} & PCG (CirCor 5-fold) & 2D Mel ($224^2$) & Expert bounds & $\times$\tnote{e} & AUC ($0.880$) & Expert crop & Ideal bounds \\
\midrule
\textbf{Ours} & \textbf{This study} & \textbf{CirCor + CinC16} & \textbf{1D Wave / 2D Mel} & \textbf{Reg.\ $(\Delta c,\rho)$} & \textbf{\checkmark} & \textbf{mAP@0.5/0.75+MAE} & \textbf{Union + sim.} & \textbf{MIL + pert.} \\
\bottomrule
\end{tabular*}
\begin{tablenotes}[flushleft]
\scriptsize
\item[a] Standalone PCG inference without synchronized auxiliary ECG channels or manual beat initialization on test recordings.
\item[b] Strategy for handling CirCor's partial-span phase annotations ($52.50\%$ strict non-zero union, $47.50\%$ unannotated intervals).
\item[c] Evaluated on 376 Subset~A (MITHSDB) recordings requiring simultaneous 1~kHz ECG waveforms and extracted R-peak and T-wave fiducials.
\item[d] Initialized with expert ground-truth bounding boxes of the first two S1 and first two S2 beats in every test recording; \textsuperscript{e}crops test cycles from expert phase files.
\end{tablenotes}
\end{threeparttable}
\end{table*}

\subsection{Single-stage temporal event localization in physiological signals}
\label{subsec:rw_1d_detection}

Our detector draws on single-stage object and temporal action localization in computer vision and physiological sensing. In FCOS, Tian et al.~\cite{tian2019fcos} showed that per-grid classification paired with direct offset regression eliminates anchor-template tuning, and ActionFormer~\cite{zhang2022actionformer} brought this idea to high-IoU 1D temporal action localization. For physiological time series, Chambon et al.~\cite{chambon2019dosed} regressed centers and widths over default anchors in DOSED to detect $0.5\text{--}2.0\text{ s}$ sleep EEG spindles and K-complexes. In ECG analysis, Ang et al.~\cite{ang2024yolov8ecg} rendered waveforms onto 2D canvases for YOLOv8 detection, while Yan et al.~\cite{yan2026ecgyolo} integrated a Transformer encoder with a three-scale anchor-based 1D YOLOv3 head in ECGyolo on MIT-BIH arrhythmia records without reporting interval IoU or average precision. More recently, Elmi and Elmi~\cite{elmi2026apneatime} paired multi-resolution 2D spectrograms and state-space backbones with an anchor-free head in ApneaTime to locate $10\text{--}60\text{ s}$ sleep apnea episodes on a $0.5\text{ s}$ grid. Adapting anchor-free regression to S1 and S2 closures lasting only $80\text{--}150\text{ ms}$ is far tighter, because these events are two orders of magnitude shorter than apnea episodes. Accurate localization at this scale demands millisecond grid spacing, aligned convolutional receptive fields, and head-to-head comparison against unweighted and boundary-calibrated segmentation decoders.

\subsection{Automated murmur screening and weakly supervised multiple instance learning}
\label{subsec:rw_murmur_mil}

Following the 2022 George B. Moody PhysioNet Challenge on the CirCor corpus~\cite{oliveira2022circor,reyna2023physionet}, automated murmur screening branched into whole-recording and phase-informed tracks. Whole-recording models classify unsegmented 2D log-Mel spectrograms~\cite{lu2022hearheart}, multi-site variable-kernel 1D ResNets~\cite{venkataramani2022variable}, or compact self-supervised 1D waveform CNNs~\cite{ma2024edge}. The challenge-winning system of McDonald et al.~\cite{mcdonald2024parallel} paired a bidirectional gated recurrent unit over log-spectrograms with four parallel HSMMs to infer segmentation and murmur probability together. Multi-fold spectrogram ensembles achieve strong recording-level scores, yet unsegmented classifiers do not pinpoint specific systolic beats, and deep 2D backbones incur heavy activation-memory cost on embedded hardware.

To localize weak labels without full segmentation, Rohr et al.~\cite{rohr2024mil} applied attention MIL~\cite{ilse2018attention} over sample-wise waveforms and fixed 30-bin spectrogram grids without S1 or S2 boundaries. By contrast, recent phase-aligned networks, including attention CNN-BiGRUs~\cite{wu2024quality}, explainable heart-sound Transformers~\cite{althaph2025explainable}, and the hierarchical PAHNet architecture~\cite{lin2026pahnet}, extract test cardiac cycles directly from expert phase annotations rather than automated predictions. Table~\ref{tab:literature_comparison} summarizes prior work. Integrating standalone 1D and 2D high-IoU localization, partial-annotation auditing, cross-center validation, and upstream-to-downstream systolic MIL sensitivity under strict subject isolation remains an open need.

\section{Materials and methods}
\label{sec:methodology}

\subsection{Problem formulation and native 1D continuous interval regression}
\label{subsec:method_yolo1d}

Consider a standalone raw PCG recording $x_{\text{raw}} \in \mathbb{R}^{L_{\text{raw}}}$ sampled at native rate $f_{\text{raw}}$ ($4{,}000\text{ Hz}$ in CirCor and $2{,}000\text{ Hz}$ in PhysioNet/CinC 2016) with duration $T_{\text{rec}} = L_{\text{raw}} / f_{\text{raw}}$ seconds. To remove low-frequency respiratory baseline wander below $25\text{ Hz}$ and high-frequency ambient noise without shifting phase, each recording passes through a zero-phase fourth-order Butterworth bandpass filter across $25\text{--}400\text{ Hz}$ via forward--backward filtering. The filtered signal is resampled with anti-aliasing to $f_s = 1{,}000\text{ Hz}$, so each sample corresponds to $1\text{ ms}$. Recording-level standardization $x = (x_{\text{filt}} - \mu_{\text{rec}}) / (\sigma_{\text{rec}} + 10^{-8})$ is applied once before extracting sliding windows $x_w \in \mathbb{R}^{1 \times 4000}$ of length $T_w = 4.0\text{ s}$ at $50\%$ overlap ($2.0\text{ s}$ stride). Standardizing prior to windowing prevents artificial variance shrinkage when clean training spans shorter than $4.0\text{ s}$ are zero-padded on the right to the zero post-standardization baseline. Because forward--backward filtering and $4.0\text{ s}$ framing require lookahead, real-time execution refers to sliding-window updates every $2.0\text{ s}$ rather than zero-delay sample-by-sample causal filtering. Reference labels specify valve-closure intervals $\mathcal{G}$ with onset $s_n$, offset $e_n$ in seconds, and class $y_n \in \{0, 1\}$ for S1 and S2.

Physiological S1 and S2 durations span a compact $80\text{--}150\text{ ms}$ range with less than a twofold scale variation. Our native 1D detector family, YOLO-1D, therefore uses a single-scale four-stage stride-16 convolutional encoder instead of a multi-branch feature pyramid. It maps $x_w \in \mathbb{R}^{1 \times 4000}$ to a temporal grid $\mathbf{F} \in \mathbb{R}^{C_{\text{out}} \times G}$ with total stride $S = 16$, grid length $G = 250$, and step $\Delta t = 16\text{ ms}$. Every basic convolutional unit uses a bias-free odd-kernel 1D convolution with symmetric half-kernel padding, batch normalization, and SiLU activation. To test deployment scalability and residual optimization, we construct three 1D encoder variants. First, the ultra-light YOLO-1D-Basic model comprises $131{,}924$ parameters and $35.6\text{ MMACs}$ per window. It pairs a stride-2 kernel-7 stem with three stride-2 kernel-3 stages across channels $16 \to 32 \to 64 \to 128$ and one stride-1 refinement layer, giving an analytical receptive field of $67\text{ ms}$ in the backbone and $99\text{ ms}$ through the detection head. Second, our primary residual detector, YOLO-1D-Res, contains $2{,}078{,}628$ parameters and $658.0\text{ MMACs}$ per window. It doubles channel widths to $32 \to 64 \to 128 \to 256$ and adds three identity-shortcut residual blocks after each of the last three downsampling stages across 23 backbone convolutions. This increases the receptive field to $403\text{ ms}$ in the backbone and $435\text{ ms}$ through the full head, covering a typical pediatric S1--systole--S2 complex while remaining shorter than a complete cardiac cycle below $70\text{ bpm}$. Third, YOLO-1D-Plain matches the exact $2{,}078{,}628$ parameters, depth, widths, kernel sizes, and $435\text{ ms}$ receptive field of YOLO-1D-Res while omitting identity shortcuts.

Following decoupled single-stage detection~\cite{tian2019fcos,zhang2022actionformer}, the stride-16 feature map $\mathbf{F}$ feeds two parallel branches, each built from a width-halving kernel-3 convolutional block and a pointwise $1 \times 1$ projection. The classification branch outputs per-class logits $\mathbf{Z}_{\text{cls}} \in \mathbb{R}^{2 \times G}$ with independent sigmoid probabilities $\hat{p}_{c,i}$ for S1 and S2 at each grid cell $i \in \{0, \dots, G-1\}$. In parallel, the regression branch predicts shared center-offset and log-duration parameters $\Delta\hat{c}_i$ and $\rho_i$ at active locations, which decode into continuous window-local onset and offset times $[\hat{s}_i, \hat{e}_i]$ via
\begin{equation}
\begin{aligned}
\hat{c}_i &= i + \tanh(\Delta\hat{c}_i), \qquad \hat{w}_i = \exp(\rho_i), \\
[\hat{s}_i, \hat{e}_i] &= \Big[\big(\hat{c}_i - \tfrac{1}{2}\hat{w}_i\big)\Delta t,\; \big(\hat{c}_i + \tfrac{1}{2}\hat{w}_i\big)\Delta t\Big].
\end{aligned}
\label{eq:box_decode}
\end{equation}
Because every downsampling and residual layer uses odd kernels with symmetric padding, four stride-2 stages center the input-gradient support of cell $i$ symmetrically over $[16i - 217, 16i + 217]\text{ ms}$ in YOLO-1D-Res. Both the physical receptive-field center and the zero-offset origin $\Delta\hat{c}_i = 0$ in Eq.~\eqref{eq:box_decode} coincide at $t_i^{\text{1D}} = 16i\text{ ms}$. Consequently, $\tanh(\Delta\hat{c}_i) \in (-1, 1)$ regresses geometric midpoints smoothly within $\pm 16\text{ ms}$ of each grid center, while $\exp(\rho_i)$ predicts positive continuous durations without anchor templates.

For any sliding window $W_m = [t_{m,0}, t_{m,0} + T_w]$, training target assignment and window evaluation retain only strictly interior ground-truth events satisfying $s_n \ge t_{m,0}$ and $e_n \le t_{m,0} + T_w$. Fragments crossing window boundaries are excluded from that window and captured intact in adjacent $50\%$-overlapping windows. Each interior event has normalized window-local center $c_{\text{norm}} = (s_n + e_n - 2t_{m,0})/(2T_w)$ and duration $w_{\text{norm}} = (e_n - s_n)/T_w$. We assign each event to the clamped nearest grid index $g^* \in \{0, \dots, G-1\}$ obtained by rounding $c_{\text{norm}} G$, setting binary label $Y_{\text{cls}, y_n, g^*} = 1$, offset target $\Delta c^*_{g^*} = c_{\text{norm}} G - g^*$, and log-duration target $\rho^*_{g^*} = \ln(\max(0.1, w_{\text{norm}} G))$. Over a mini-batch of $B$ windows with positive grid set $\mathcal{P}$ containing all active batch--grid pairs, training minimizes full-grid binary cross-entropy plus positive-cell Smooth-$L_1$ regression at $\beta = 0.1$:
\begin{equation}
\begin{aligned}
\mathcal{L}_{\text{det}} &= \frac{1}{2BG} \sum_{b=1}^{B}\sum_{c=0}^{1}\sum_{i=0}^{G-1} \operatorname{BCEWithLogits}\big(Z_{\text{cls},b,c,i}, Y_{\text{cls},b,c,i}\big) \\
&\quad + \frac{1}{2|\mathcal{P}|} \sum_{(b,i) \in \mathcal{P}} \Big[\ell_{\beta}\big(\tanh(\Delta\hat{c}_{b,i}) - \Delta c^*_{b,i}\big) + \ell_{\beta}\big(\rho_{b,i} - \rho^*_{b,i}\big)\Big],
\end{aligned}
\label{eq:yolo_loss}
\end{equation}
where $\ell_{\beta}(u) = u^2 / (2\beta)$ for $|u| < \beta$ and $|u| - \beta/2$ otherwise, with the regression term vanishing when $|\mathcal{P}| = 0$. Across overlapping test windows, candidate intervals above confidence $0.05$ are projected to recording coordinates and merged via score-sorted, class-aware 1D non-maximum suppression (NMS) at $\text{IoU}_{\text{NMS}} = 0.50$. Running NMS independently within S1 and S2 prevents loud S1 detections from suppressing closely spaced tachycardic S2 beats. On the deduplicated beat stream with median inter-beat interval $T_{\text{med}}$, we also test three optional sequence filters. Isolated-beat removal discards detections lacking a same-class neighbor within $2T_{\text{med}}$. Strict alternation pruning keeps only the highest-scoring candidate in consecutive same-class runs, whereas rhythm-consistency down-weighting multiplies alternation-violating confidences by $0.5$ without deleting candidates.

\subsection{Phase-aligned 2D spectrogram detector and segmentation controls}
\label{subsec:method_stft_2d}

To compare 1D waveform and 2D time--frequency models without phase offsets or capacity mismatches, we align the short-time Fourier transform (STFT) grid directly with the $G = 250$ temporal bins $[16i, 16i+16)\text{ ms}$ centered at $t_i^{\text{seg}} = 16i + 8\text{ ms}$. On a 64-bin log-Mel spectrogram spanning $25\text{--}400\text{ Hz}$ with a $128\text{ ms}$ Hann window and $16\text{ ms}$ hop, causal framing shifts acoustic centers by $-56\text{ ms}$ relative to $t_i^{\text{seg}}$. Symmetric reflective padding of $56$ samples at both ends of each $4{,}000$-sample window produces $4{,}112$ samples and exactly $G = 250$ frames spanning $[16i - 56, 16i + 72)\text{ ms}$, placing each frame center at
\begin{equation}
t_i^{\text{STFT}} = \tfrac{1}{2}\big[(16i - 56) + (16i + 71)\big] = 16i + 7.5\text{ ms} \approx t_i^{\text{seg}},
\label{eq:stft_align}
\end{equation}
within $0.5\text{ ms}$ of the discrete segmentation bin center and with less than $0.0012\text{ dB}$ discrepancy between GPU and CPU spectrograms. In 2D interval regression, this $+7.5\text{ ms}$ offset relative to the $16i\text{ ms}$ decoding origin lies well inside the monotonic range of $\tanh(\Delta\hat{c}_i)$.

From this phase-aligned $64 \times 250$ log-Mel representation, we build four 2D architectures whose analytical temporal receptive fields follow $T_{\text{RF}} = N_{\text{fft}} + (R_t - 1)H$ for $R_t$ temporal feature frames and hop $H = 16\text{ ms}$. A compact plain baseline, 2D-MelSeg ($72{,}211$ parameters, $T_{\text{RF}} = 224\text{ ms}$, $R_t = 7$), isolates zero-phase STFT alignment against unaligned causal framing. At matched $\sim$2.08M-parameter residual capacity, 2D-MelSegRes contains $2{,}071{,}897$ parameters across channels $19 \to 39 \to 78 \to 155$ ($2{,}690.9\text{ MMACs/s}$, $T_{\text{RF}} = 864\text{ ms}$, $R_t = 47$). It performs three-class per-frame segmentation over background, S1, and S2 under either class-weighted cross-entropy ($[0.4, 2.0, 2.0]$) or unweighted cross-entropy ($[1.0, 1.0, 1.0]$) across all three random seeds to test whether foreground upweighting explains high-IoU loss. Our matched 2D interval detector, 2D-MelRes-YOLO, uses $2{,}076{,}422$ parameters across channels $19 \to 38 \to 76 \to 153$ ($2{,}603.3\text{ MMACs/s}$, $T_{\text{RF}} = 896\text{ ms}$, $R_t = 49$). It keeps the same 2D residual backbone topology while replacing frame classification with the center--duration regression head of Eq.~\eqref{eq:box_decode}. To benchmark frame segmentation at its strongest post-processing operating point, we grid-calibrate sub-frame linearly interpolated probability thresholds $\tau_p^* \in [0.20, 0.85]$ and symmetric boundary erosion $\delta_{\text{erode}}^* \in [-8, +28]\text{ ms}$ per side ($\hat{s} \leftarrow \hat{s} + \delta_{\text{erode}}^*$, $\hat{e} \leftarrow \hat{e} - \delta_{\text{erode}}^*$) exclusively on subject-disjoint validation data. We also compare regressed centers $\hat{c}_i$ against parabolic frame-probability peaks when both use fixed training class-mean durations of $119.3\text{ ms}$ for S1 and $105.5\text{ ms}$ for S2.

\subsection{Clinical cohorts, partial-span auditing, and evaluation protocol}
\label{subsec:method_dual_regime}

Model development and controlled ablations used the CirCor DigiScope Phonocardiogram Dataset v1.0.3~\cite{oliveira2022circor,reyna2023physionet}, comprising $3{,}163$ recordings totaling $20.09\text{ h}$ across aortic, pulmonic, tricuspid, and mitral sites from $942$ visit records. Graph component analysis of repeat-visit links across the 2014 and 2015 screening campaigns identifies $70$ repeat-visit pairs spanning $140$ visits and $872$ unique natural subjects. In the historical visit-level split of $660/141/141$ visits for detection and $620/129/125$ visits for murmur classification after excluding $68$ unknown-murmur records~\cite{mcdonald2024parallel,lin2026pahnet}, training and validation shared $14$ detection and $10$ murmur repeat-visit children. Meanwhile, the test set contained $17$ detection and $15$ murmur visits linked to training or validation subjects plus one concordant-negative internal repeat pair. We therefore define a cross-stage subject-disjoint partition as our primary benchmark while retaining the visit-level split for literature comparison. Dropping validation visits linked to training yields $126$ subject-disjoint validation subjects ($1{,}477$ strict-union windows) for locking detection thresholds $\tau_{\text{det,val}}^*$ and erosion parameters $(\tau_p^*, \delta_{\text{erode}}^*)$, plus $118$ validation subjects for locking murmur thresholds $\tau_{\text{val}}^*$. Dropping test visits linked to training or validation and aggregating repeat visits per subject yields $123$ test subjects ($400$ recordings, $4{,}165$ full windows, and $1{,}607$ strict-union windows) for localization. Downstream murmur probing evaluates $109$ test subjects ($23$ Murmur Present, including $22$ systolic and one isolated early-diastolic case, and $86$ Murmur Absent).

Auditing all $3{,}163$ CirCor expert phase files explains why full-recording evaluation is confounded by partial labeling. While the outer annotated bounds
\begin{equation}
t_{\text{ann,s}} = \min_{\{j : q_j > 0\}} a_j, \qquad t_{\text{ann,e}} = \max_{\{j : q_j > 0\}} b_j
\label{eq:ann_span}
\end{equation}
span $52.86\%$ of corpus duration, $158$ recordings contain explicit unannotated rows $q_j = 0$ inside $[t_{\text{ann,s}}, t_{\text{ann,e}}]$, and $164$ recordings contain internal unannotated gaps of at least $10\text{ ms}$. Merging all labeled intervals produces the deduplicated non-zero union $\mathcal{A} = \bigcup_{\{j : q_j > 0\}} [a_j, b_j]$, covering $52.50\%$ of corpus duration and leaving $47.50\%$ unannotated. For each $4.0\text{ s}$ sliding window $W_m = [t_{m,0}, t_{m,1}]$ with valid unpadded support $\tilde{W}_m$, the non-zero union coverage
\begin{equation}
\text{cov}_{\cup}(W_m) = \frac{\big|\tilde{W}_m \cap \mathcal{A}\big|}{\big|\tilde{W}_m\big|} \in [0, 1]
\label{eq:win_cov}
\end{equation}
partitions all windows into four disjoint regimes: purely unannotated ($\text{cov}_{\cup} = 0$), partially labeled or internally gapped ($0 < \text{cov}_{\cup} < 0.95$), near-complete with at most $200\text{ ms}$ edge overhang ($0.95 \le \text{cov}_{\cup} < 1.00$), and strict union-verified ($\text{cov}_{\cup} = 1.00$) where every millisecond holds a verified physiological state. We pair naive full-window evaluation across $\text{cov}_{\cup} \in [0, 1]$ with strict-union evaluation at $\text{cov}_{\cup} = 1.00$. To quantify false-positive penalties from missing labels, we also evaluate full windows after masking predictions whose centers fall outside $\mathcal{A}$. Finally, we compare full-recording training against clean-span training sampled inside $[t_{\text{ann,s}}, t_{\text{ann,e}}]$, zero-masking post-standardized tails on the $337$ recordings whose annotated span is shorter than $4.0\text{ s}$.

External zero-shot transfer was tested across all six clinical databases (Subsets~A--F) of the PhysioNet/CinC 2016 archive~\cite{liu2016open}. Auditing all $3{,}153$ reference files totaling $19.73\text{ h}$ and removing $280$ purely noisy unlabeled files leaves $2{,}873$ interpretable recordings. Of these, $2{,}863$ contain at least one contiguous $4.0\text{ s}$ valid span, giving $28{,}161$ strict windows and $285{,}218$ S1 and S2 events across $2{,}262$ best-available subject clusters. These cohorts include mostly adult patients plus pediatric and adolescent subjects down to age $10$ in Subset~E and age $16$ in Subset~F. All models transferred zero-shot using CirCor validation-locked thresholds $\tau_{\text{det,val}}^*$. Because external recordings have slower heart rates (median $72.3\text{ bpm}$, 10th percentile $57.8\text{ bpm}$), we tested both fixed-prior LR-HSMM and heart-rate-adapted LR-HSMM using per-recording homomorphic envelope autocorrelation scaling~\cite{springer2016lrhsmm}, which reached $3.83\text{ bpm}$ heart-rate MAE. Separately, across the $2{,}753$ fully annotated CinC 2016 recordings ($27{,}427$ windows), we simulated CirCor's labeling pattern by keeping a contiguous $52.50\%$ span per recording across five placement seeds and masking the remaining $47.50\%$ to measure how often detections in unannotated intervals match real hidden heartbeats.

Every neural model was trained across three deterministic seeds ($s \in \{42, 43, 44\}$) for 30 epochs using Adam (learning rate $10^{-3}$, weight decay $10^{-4}$, batch size $32$). Per-class 101-point interpolated average precision at $\text{IoU}$ thresholds $0.50$ and $0.75$ computes exact floating-point recall $r_k = \text{TP}_k / N_{\text{GT},c}$ without denominator epsilons whenever $N_{\text{GT},c} > 0$ and averages over present classes. Paired comparisons report subject-cluster percentile bootstrap 95\% confidence intervals (CIs) and two-sided empirical $p$-values from 10,000 resamples~\cite{reyna2023physionet,mcdonald2024parallel}. Latency and memory were benchmarked on two systems: a desktop workstation (single-core Intel x86 CPU and NVIDIA RTX~A4000 16~GB GPU) and a physical 25~W NVIDIA Jetson Orin Nano Super developer kit (6-core ARM Cortex-A78AE CPU, Ampere GPU, and $3.5\text{ GiB}$ usable unified memory). Profiling separates pure GPU kernel execution from full audio-to-output latency, and separates intrinsic FP32 tensor memory from total device memory including cuDNN workspaces.

\subsection{Exploratory systolic multiple instance murmur probe}
\label{subsec:method_murmur_mil}

To test whether upstream S1 and S2 boundaries support recording-level systolic murmur screening ($Y_p \in \{0, 1\}$ for Absent vs.\ Present), we pair consecutive detections within each $4.0\text{ s}$ window $W_m = [t_{m,0}, t_{m,0} + T_w]$. Whenever an S1 offset precedes the next S2 onset ($e_{\text{S1},k} < s_{\text{S2},k}$), we form a candidate systolic interval $[s_{\text{sys},k}, e_{\text{sys},k}] = [e_{\text{S1},k}, s_{\text{S2},k}]$ with geometric-mean boundary confidence $c_k = \sqrt{\nu_{\text{S1},k}\nu_{\text{S2},k}}$ ($K_w$ pairs per window). Window-local times project onto clamped stride-16 grid indices $[g_{0,k}, g_{1,k}] \subset \{0, \dots, G-1\}$ via
\begin{equation}
\begin{aligned}
g_{0,k} &= \max\!\Big(0, \min\!\Big(G-1, \big\lfloor (s_{\text{sys},k} - t_{m,0}) f_s / S \big\rfloor\Big)\Big), \\
g_{1,k} &= \max\!\Big(g_{0,k}, \min\!\Big(G-1, \big\lfloor \big((e_{\text{sys},k} - t_{m,0}) f_s - 1\big) / S \big\rfloor\Big)\Big).
\end{aligned}
\label{eq:grid_clamp}
\end{equation}

\begin{figure*}[!t]
\centering
\includegraphics[width=\textwidth]{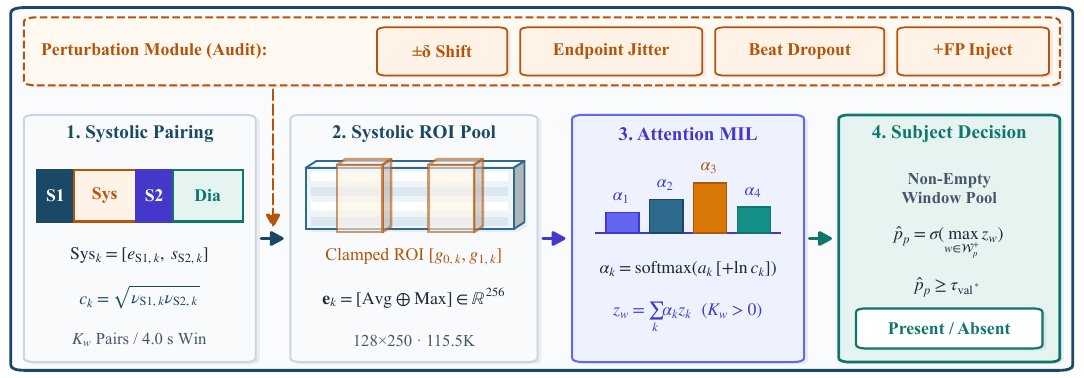}
\caption{Exploratory systolic MurmurMIL probe and test-time parametric boundary perturbation protocol. Chronologically paired systolic intervals $\text{Sys}_k = [e_{\text{S1},k}, s_{\text{S2},k}]$ with geometric boundary confidence $c_k = \sqrt{\nu_{\text{S1},k}\nu_{\text{S2},k}}$ are projected onto clamped feature-grid indices $[g_{0,k}, g_{1,k}]$ across the $128\times 250$ lightweight 1D backbone ($115.5\text{K}$ parameters, $0.44\text{ MiB}$) via concatenated average-and-max ROI pooling ($\mathbf{e}_k \in \mathbb{R}^{256}$), aggregated by softmax attention ($\alpha_k = \text{softmax}(a_k\,[+\ln c_k])$) over non-empty bags ($K_w > 0$), and scored across non-empty windows $\mathcal{W}_p^+$ against $\tau_{\text{val}}^*$. The top perturbation module injects controlled test-time boundary shifts ($\pm\delta$), endpoint jitter, beat dropout, or false-positive intervals prior to ROI pooling.}
\label{fig:murmur_mil}
\end{figure*}

As shown in Fig.~\ref{fig:murmur_mil}, MurmurMIL contains $115{,}538$ parameters ($0.44\text{ MiB}$, $11.7\text{ MMACs/s}$). It encodes $x_w \in \mathbb{R}^{1 \times 4000}$ through the lightweight stride-16 1D backbone $\mathbf{F}_{\text{mil}} \in \mathbb{R}^{128 \times 250}$ and pools each systolic region $[g_{0,k}, g_{1,k}]$ by concatenating temporal average and max pooling:
\begin{equation}
\mathbf{e}_k = \Big[\tfrac{1}{g_{1,k} - g_{0,k} + 1}\!\sum_{g=g_{0,k}}^{g_{1,k}} \mathbf{F}_{\text{mil},:,g} \oplus \!\max_{g_{0,k} \le g \le g_{1,k}} \mathbf{F}_{\text{mil},:,g}\Big] \in \mathbb{R}^{256}.
\label{eq:roi_pool}
\end{equation}
Each instance embedding $\mathbf{e}_k$ yields a murmur logit $z_k = \mathbf{w}_2^\top \operatorname{ReLU}(\mathbf{W}_1 \mathbf{e}_k + \mathbf{b}_1) + b_2$ and linear attention score $a_k = \mathbf{w}_a^\top \mathbf{e}_k + b_a$, aggregated across $K_w > 0$ instances by softmax attention:
\begin{equation}
\alpha_k = \frac{\exp(\tilde{a}_k)}{\sum_{j=1}^{K_w} \exp(\tilde{a}_j)}, \qquad z_w = \sum_{k=1}^{K_w} \alpha_k z_k,
\label{eq:mil_attn}
\end{equation}
where $\tilde{a}_k = a_k$ in standard attention MIL and
\begin{equation}
\tilde{a}_k = a_k + \ln\big(\sqrt{\nu_{\text{S1},k}\nu_{\text{S2},k}} + \epsilon\big), \qquad \epsilon = 10^{-6},
\label{eq:conf_prior}
\end{equation}
when using the zero-retraining boundary-confidence log-prior. Assigning logit zero to empty windows ($K_w = 0$) would yield a $0.50$ probability and inflate scores on negative subjects. Subject scoring therefore aggregates strictly over the non-empty window set $\mathcal{W}_p^+ = \{w \in \mathcal{W}_p : K_w > 0\}$:
\begin{equation}
\hat{p}_p = \sigma\!\Big(\max_{w \in \mathcal{W}_p^+} z_w\Big), \qquad \hat{y}_p = \mathbb{I}\big[\hat{p}_p \ge \tau_{\text{val}}^*\big],
\label{eq:patient_agg}
\end{equation}
using fallback logit $-5.0$ if $\mathcal{W}_p^+ = \emptyset$ and locking $\tau_{\text{val}}^*$ on the $118$ validation subjects to maximize balanced accuracy. Over $B$ non-empty window bags with instance counts $\{K_b\}_{b=1}^B$, training minimizes the batch-concatenated instance mean plus bag mean with positive class weight $w_+ = 3.0$:
\begin{equation}
\begin{aligned}
\mathcal{L}_{\text{MIL}} &= \frac{1}{\sum_{b=1}^{B} K_b}\sum_{b=1}^{B}\sum_{k=1}^{K_b}\operatorname{BCEWithLogits}\big(z_{b,k}, y_{\text{inst},b};\, w_+ = 3.0\big) \\
&\quad + \frac{1}{B}\sum_{b=1}^{B}\operatorname{BCEWithLogits}\big(z_b, y_b;\, w_+ = 3.0\big),
\end{aligned}
\label{eq:mil_loss}
\end{equation}
where $y_b \in \{0, 1\}$ is the subject label and $y_{\text{inst},b}$ indicates documented systolic murmur presence (defaulting to $y_b$ in unsegmented controls). Two capacity-matched 115.5K-parameter unsegmented controls serve as baselines: Uniform 5-Bin Grid MIL over fixed $800\text{ ms}$ bins, and Random-Interval MIL sampling $K_w = 4$ physiological-duration segments per window across five test sub-seeds. Both controls are trained on full $\sim$23~s recordings and $\sim$12~s annotated spans.

\subsection{Parametric upstream-to-downstream boundary perturbation protocol}
\label{subsec:method_perturbation}

To measure how upstream localization errors affect downstream systolic murmur screening on the 109-subject cohort, we evaluate the frozen 3-seed Expert-Span MurmurMIL models and the single-seed reference checkpoint while perturbing test expert systolic intervals $\{[s_{\text{sys}}^{(k)}, e_{\text{sys}}^{(k)}]\}$ prior to feature-grid pooling. Four controlled perturbations are applied under non-empty window pooling. First, rigid phase shifts translate every interval to $[s_{\text{sys}}^{(k)} + \delta, e_{\text{sys}}^{(k)} + \delta]$ across $\delta \in \{\pm 16, \pm 32, \pm 48, \pm 64, \pm 100\}\text{ ms}$ to simulate systematic onset or offset bias. Second, independent zero-mean boundary jitter shifts each endpoint to $[s_{\text{sys}}^{(k)} + \epsilon_{s,k}, e_{\text{sys}}^{(k)} + \epsilon_{e,k}]$ drawn from uniform $\mathcal{U}[-\tau, +\tau]$ or Gaussian $\mathcal{N}(0, \sigma_{\text{jit}}^2)$ distributions for $\tau, \sigma_{\text{jit}} \in \{16, 32, 48, 64, 100\}\text{ ms}$ across five Monte Carlo trials. Third, beat dropout discards each interval with probability $p_{\text{drop}} \in \{10\%, 25\%, 50\%, 75\%\}$ across five trials to simulate missed beats. Fourth, false-positive injection adds $n_{\text{FP}} \in \{1, 2, 4\}$ non-systolic $150\text{--}300\text{ ms}$ intervals from valve closures or diastole to each $4.0\text{ s}$ window across five trials.

\section{Experimental results}
\label{sec:experiments}

\subsection{Partial-span annotation auditing and baseline CirCor localization}
\label{subsec:res_dual_regime}

\begin{figure*}[tp]
\centering
\includegraphics[width=\textwidth]{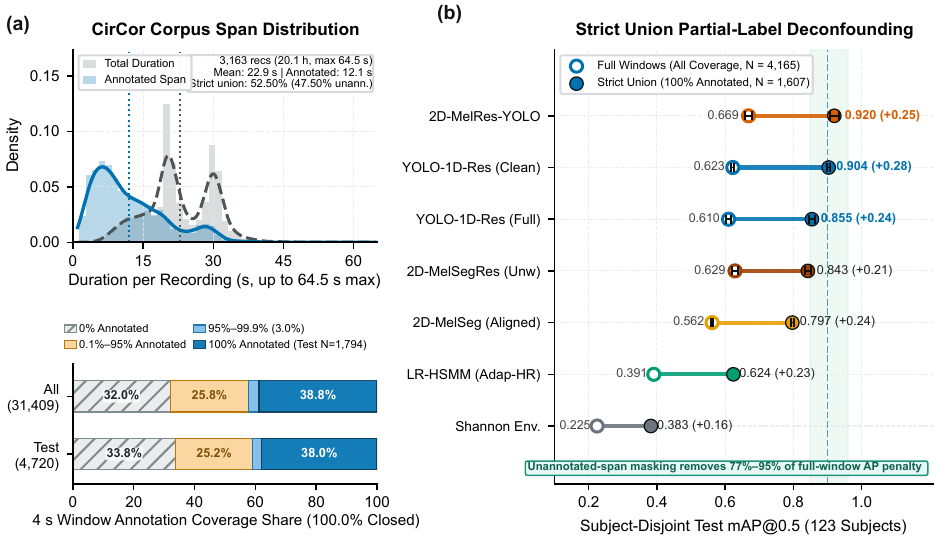}
\caption{Corpus-wide partial-annotation audit of the CirCor DigiScope repository across 3,163 recordings (20.09~h) and S1/S2 localization evaluation under exact 101-point AP. \textbf{(a)} Recording duration versus expert-annotated span ($52.50\%$ strict non-zero union, $47.50\%$ unannotated) and closed four-regime coverage partition across all 31,409 corpus windows and 4,720 retrospective test windows. \textbf{(b)} Subject-disjoint comparison across 123 subjects from full windows ($N=4{,}165$) to strict-union windows ($100\%$ annotated, $N=1{,}607$; error bars show $\pm 1\text{ SD}$ across 3 seeds), where masking detections in unannotated spans removes $77\%\text{--}95\%$ of the full-window AP penalty.}
\label{fig:partial_span}
\end{figure*}

Figure~\ref{fig:partial_span}(a) summarizes annotation coverage across all 3,163 CirCor recordings. Recordings average $22.87 \pm 7.28\text{ s}$ (up to $64.51\text{ s}$), while expert labels cover a deduplicated union of $52.50\%$, leaving $38.8\%$ of all $31{,}409$ corpus windows and $38.0\%$ of visit-level test windows ($N=1{,}794$) fully annotated at $\text{cov}_{\cup} = 1.00$. As shown in Fig.~\ref{fig:partial_span}(b) and Table~\ref{tab:s1s2_dual_regime}, scoring across all $4{,}165$ full windows of the 123-subject cohort severely depresses apparent precision because valid heartbeats inside unannotated spans count as false positives. Moving from naive full windows to strict-union windows ($N=1{,}607$) raises $\text{mAP}@0.5$ from $0.6226$ to $0.9037$ for clean-span YOLO-1D-Res, from $0.6319$ to $0.9074$ for clean-span YOLO-1D-Plain, and from $0.6688$ to $0.9202$ for 2D-MelRes-YOLO. Masking predictions whose centers fall outside annotated spans across all $4{,}165$ full windows removes $95.2\%$ of this gap on clean-span YOLO-1D-Res (recovering $\text{mAP}@0.5$ to $0.8902$), $94.0\%$ on YOLO-1D-Plain, and $92.3\%$ on 2D-MelRes-YOLO. Because CirCor lacks ground-truth labels in unannotated regions, we tested this effect directly via our $52.50\%$ partial-span simulation on $2{,}753$ fully labeled CinC 2016 recordings ($27{,}427$ windows; Appendix Table~\ref{tab:subject_and_cinc_subsets}B). Hiding $47.50\%$ of labels reduces naive full-window $\text{mAP}@0.5$ from $0.8396$ to $0.4911$ on 2D-MelRes-YOLO and from $0.5724$ to $0.3327$ on YOLO-1D-Res. Within the masked intervals, $95.8\%$ and $94.7\%$ of detections match true hidden heartbeats at $\text{IoU} \ge 0.5$, while strict-union filtering recovers true full-recording oracle $\text{mAP}@0.5$ within $+0.0072$ and $+0.0028$.

\begin{table*}[tp]
\centering
\begin{threeparttable}
\caption{Heart sound S1 and S2 interval localization on the subject-disjoint CirCor DigiScope cohort (123 subjects, 400 recordings, $N=1{,}607$ strict-union windows; 141-visit retrospective split alongside) and zero-shot external transfer to PhysioNet/CinC 2016 (2,863 recordings, $N=28{,}161$ strict windows across six centers, exact 101-point AP).}
\label{tab:s1s2_dual_regime}
\scriptsize
\setlength{\tabcolsep}{1.9pt}
\renewcommand{\arraystretch}{1.15}
\begin{tabular*}{\textwidth}{@{\extracolsep{\fill}}llcccccccc@{}}
\toprule
 & & & \multicolumn{3}{c}{\textbf{Subject-Disjoint CirCor ($N=1{,}607$)\tnote{a}}} & Retro.\tnote{a} & \multicolumn{3}{c}{\textbf{Zero-Shot PhysioNet/CinC 2016 ($N=28{,}161$)\tnote{b}}} \\
\cmidrule(lr){4-6} \cmidrule(lr){7-7} \cmidrule(lr){8-10}
Model (3 Seeds) & Params & Full Win.\ ($4{,}165$) & $\text{mAP}@0.5$ & $\text{mAP}@0.75$ & Fz.\ $F_1$ ($0.5/0.75$) & 141-Vis.\ ($1{,}794$) & $\text{mAP}@0.5$ & $\text{mAP}@0.75$ & Fz.\ $F_1@0.5$ / MAE \\
\midrule
Shannon Envelope & 0 & 0.2247 / 0.0248 & 0.3825 & 0.0385 & 0.5868 / 0.1834 & 0.3853 / 0.0373 & 0.4701 & 0.0342 & 0.6639 / 23.7 \\
LR-HSMM (Energy, 2-ch) & 332 & 0.2682 / 0.0645 & 0.4300 & 0.1078 & 0.6152 / 0.3040 & 0.4303 / 0.1077 & --- & --- & --- \\
LR-HSMM (Fixed HR)\tnote{c} & 352 & 0.3706 / 0.1104 & 0.5884 & 0.1773 & 0.7353 / 0.4026 & 0.5877 / 0.1760 & 0.1884 & 0.0862 & 0.3232 / 14.0 \\
LR-HSMM (Adaptive-HR)\tnote{c} & 352 & 0.3910 / 0.1146 & 0.6242 & 0.1893 & 0.7548 / 0.4141 & 0.6309 / 0.1926 & 0.3853 & 0.2086 & 0.5426 / 12.8 \\
\midrule
YOLO-1D-Plain (Full Rec.)\tnote{d} & 2.08M & 0.6059 / 0.4111 & 0.8530$\pm$0.0145 & 0.6069$\pm$0.0183 & 0.8196 / 0.6776 & 0.8572 / 0.6153 & 0.6209$\pm$0.0519 & 0.4946$\pm$0.0302 & 0.6231 / 9.4 \\
YOLO-1D-Res (Full Rec.)\tnote{d} & 2.08M & 0.6102 / 0.4076 & 0.8547$\pm$0.0080 & 0.6011$\pm$0.0059 & 0.8238 / 0.6776 & 0.8610 / 0.6094 & 0.5375$\pm$0.1359 & 0.4018$\pm$0.1097 & 0.5885 / 10.6 \\
\midrule
\textbf{YOLO-1D-Plain (Clean Span)} & 2.08M & 0.6319 / 0.4232 & 0.9074$\pm$0.0052 & 0.6335$\pm$0.0305 & 0.8625 / 0.7025 & 0.9109 / 0.6388 & 0.6348$\pm$0.0301 & 0.4655$\pm$0.0118 & 0.6372 / 10.4 \\
\textbf{YOLO-1D-Res (Clean Span)} & 2.08M & 0.6226 / 0.4153 & 0.9037$\pm$0.0047 & 0.6322$\pm$0.0210 & 0.8586 / 0.7040 & 0.9078 / 0.6398 & 0.6196$\pm$0.0466 & 0.4692$\pm$0.0664 & 0.6109 / 9.7 \\
\midrule
2D-MelSegRes (Weighted) & 2.07M & 0.6862 / 0.3360 & 0.9111$\pm$0.0031 & 0.4449$\pm$0.0606 & 0.9290 / 0.6175 & 0.9145 / 0.4382 & 0.8741$\pm$0.0052 & 0.3773$\pm$0.0647 & 0.8910 / 17.3 \\
2D-MelSegRes (Wtd.\ Shrunk) & 2.07M & 0.6871 / 0.4324 & 0.9106$\pm$0.0048 & 0.5920$\pm$0.0204 & 0.9300 / 0.7139 & 0.9156 / 0.5975 & 0.8686$\pm$0.0031 & 0.5920$\pm$0.0466 & 0.8907 / 12.1 \\
2D-MelSegRes (Unweighted) & 2.07M & 0.6290 / 0.3675 & 0.8427$\pm$0.0086 & 0.5119$\pm$0.0117 & 0.8888 / 0.6549 & 0.8491 / 0.5215 & 0.7941$\pm$0.0120 & 0.5409$\pm$0.0464 & 0.8486 / 12.1 \\
2D-MelSegRes (Unw.\ Shrunk) & 2.07M & 0.6774 / 0.4186 & 0.8959$\pm$0.0066 & 0.5730$\pm$0.0531 & 0.9159 / 0.6999 & 0.9022 / 0.5803 & 0.8377$\pm$0.0047 & 0.5552$\pm$0.1074 & 0.8630 / 12.4 \\
\textbf{2D-MelRes-YOLO} & 2.08M & 0.6688 / 0.4522 & \textbf{0.9202$\pm$0.0127} & \textbf{0.6449$\pm$0.0133} & 0.9023 / \textbf{0.7313} & \textbf{0.9218 / 0.6478} & 0.8461$\pm$0.0113 & \textbf{0.6303$\pm$0.0169} & 0.8250 / 10.5 \\
\bottomrule
\end{tabular*}
\begin{tablenotes}[flushleft]
\scriptsize
\item[a] Subject-disjoint CirCor excludes all repeat-visit subject overlaps across training, validation, and test splits; operating thresholds $\tau_{\text{det,val}}^*$ and boundary shrinkage $(\tau_p^*, \delta_{\text{erode}}^*)$ are locked on 126 validation subjects ($N=1{,}477$). Full Win.\ ($4{,}165$) and 141-Vis.\ ($1{,}794$) list $\text{mAP}@0.5 / \text{mAP}@0.75$.
\item[b] Zero-shot evaluation on PhysioNet/CinC 2016~\cite{liu2016open} using CirCor-locked $\tau_{\text{det,val}}^*$ with zero target tuning; MAE is boundary mean absolute error in ms.
\item[c] Adaptive-HR LR-HSMM scales Gaussian sojourn-time priors per recording via homomorphic envelope autocorrelation~\cite{springer2016lrhsmm}.
\item[d] Single-seed reference checkpoints (Appendix Table~\ref{tab:subject_and_cinc_subsets}A): 131.9K-parameter YOLO-1D-Basic reaches $0.7951 / 0.5237$ on CirCor and $0.4588 / 0.2850$ on CinC 2016.
\end{tablenotes}
\end{threeparttable}
\end{table*}

On this unbiased 123-subject CirCor benchmark (Table~\ref{tab:s1s2_dual_regime}), scaling Markovian duration priors via homomorphic autocorrelation lifts LR-HSMM $\text{mAP}@0.5 / \text{mAP}@0.75$ from $0.5884 / 0.1773$ to $0.6242 / 0.1893$. Clean-span YOLO-1D-Res substantially beats heart-rate-adapted LR-HSMM by $\Delta\text{mAP}@0.5 = +0.2796$ (95\% CI $[+0.2262, +0.3346]$) and $\Delta\text{mAP}@0.75 = +0.4429$ (95\% CI $[+0.4063, +0.4774]$, $p < 0.001$ for both). It matches the non-residual YOLO-1D-Plain control ($\Delta\text{mAP}@0.5 = -0.0037, p = 0.200$) while halving median validation convergence from $26$ to $14$ epochs. Clean-span training also outperforms full-recording training on 1D backbones, lifting strict-union $\text{mAP}@0.5$ from $0.8547$ to $0.9037$ on YOLO-1D-Res by avoiding unannotated frames during optimization. Within CirCor, 2D-MelRes-YOLO holds a modest $+0.0164$ edge over clean-span YOLO-1D-Res at $\text{mAP}@0.5$ ($p < 0.001$). At strict $\text{IoU} \ge 0.75$, however, the two regressors show no significant difference ($0.6449$ vs.\ $0.6322$; $\Delta = +0.0127$, 95\% CI $[-0.0078, +0.0301]$, $p = 0.236$).

\subsection{Interval regression mechanism versus frame-wise segmentation}
\label{subsec:res_paradigm}

\begin{figure*}[tp]
\centering
\includegraphics[width=\textwidth]{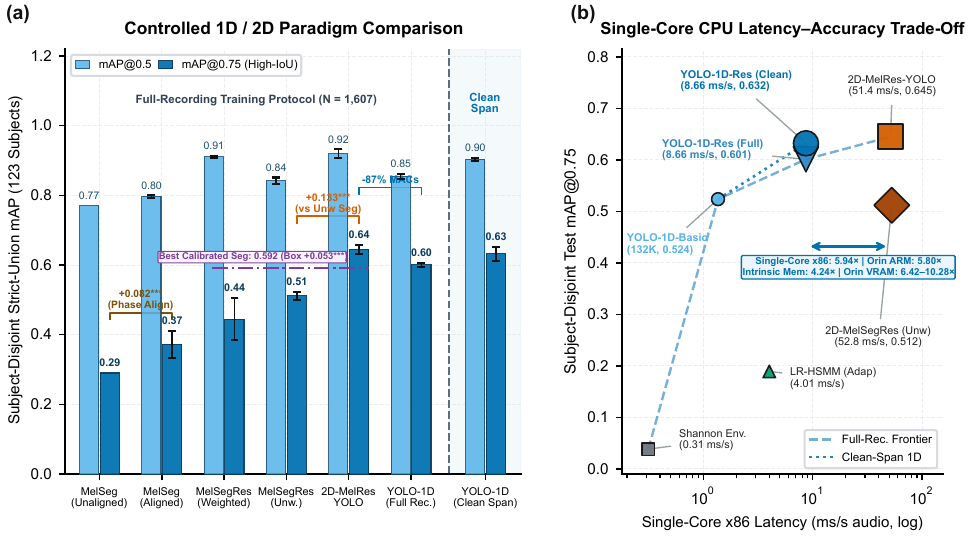}
\caption{Controlled 1D and 2D localization comparison and single-core CPU latency--accuracy trade-off on the 123-subject CirCor strict-union cohort ($N=1{,}607$). \textbf{(a)} Stepwise progression isolating zero-phase STFT alignment, class-weighted versus unweighted 2D residual frame segmentation, validation-calibrated boundary-shrunk segmentation at $0.592$, and continuous 2D and 1D interval regression. \textbf{(b)} High-IoU $\text{mAP}@0.75$ versus single-core x86 buffered window latency in $\text{ms/s}$ of audio on a logarithmic axis, annotated with Jetson Orin Nano Super ARM and memory ratios.}
\label{fig:paradigm_ladder}
\end{figure*}

To isolate why continuous interval regression beats frame-wise segmentation under strict overlap, Table~\ref{tab:paradigm_and_decoding} and Fig.~\ref{fig:paradigm_ladder}(a) test each architectural and decoding factor on the 123-subject cohort. Fixing the $-56\text{ ms}$ causal framing offset via symmetric reflective STFT alignment raises plain 2D-MelSeg $\text{mAP}@0.75$ by $+0.0819$, from $0.2902$ to $0.3721$ ($p < 0.001$). Scaling up to the 2.07M-parameter residual 2D-MelSegRes under class-weighted cross-entropy ($[0.4, 2.0, 2.0]$) lifts coarse $\text{mAP}@0.5$ to $0.9111$. However, symmetric outward boundary dilation ($+18.51\text{ ms}$ signed duration bias on CirCor and $+27.90\text{ ms}$ on CinC 2016) caps its raw $\text{mAP}@0.75$ at $0.4449$. Training the identical 2D-MelSegRes network with unweighted cross-entropy ($[1.0, 1.0, 1.0]$) eliminates this outward dilation, shifts signed duration bias to $-5.62\text{ ms}$, and raises raw $\text{mAP}@0.75$ by $+0.0670$ to $0.5119$ ($p = 0.004$). The cost is a $-0.0685$ loss in $\text{mAP}@0.5$ down to $0.8427$ ($p < 0.001$) from missed low-amplitude beats. Grid-calibrating sub-frame probability thresholds and symmetric boundary erosion $(\tau_p^*, \delta_{\text{erode}}^*)$ on the 126 validation subjects cuts signed duration bias below $1\text{ ms}$ and lifts weighted and unweighted 2D-MelSegRes to $0.5920$ and $0.5730$ in $\text{mAP}@0.75$. Even against these calibrated segmentation decoders, 2D-MelRes-YOLO ($0.6449$) keeps significant gains of $+0.0529$ (95\% CI $[+0.0386, +0.0644]$) and $+0.0720$ (95\% CI $[+0.0591, +0.0826]$, $p < 0.001$). Clean-span YOLO-1D-Res ($0.6322$) also outperforms both by $+0.0402$ and $+0.0592$ ($p < 0.001$).

\begin{table*}[tp]
\centering
\begin{threeparttable}
\caption{Controlled 1D and 2D localization comparison (Part~A; full-recording training, 3 seeds) and boundary-bias, shrinkage-calibration, midpoint-regression, and grid-quantization dissection (Part~B) on the subject-disjoint CirCor strict-union cohort (123 subjects, $N=1{,}607$ windows).}
\label{tab:paradigm_and_decoding}
\scriptsize
\setlength{\tabcolsep}{1.5pt}
\renewcommand{\arraystretch}{1.14}
\begin{tabular*}{\textwidth}{@{\extracolsep{\fill}}lllccccccc@{}}
\toprule
\multicolumn{10}{@{}l}{\textbf{Part A: Controlled 1D / 2D Paradigm Comparison (Full-Recording Training, Subject-Disjoint Strict Union $N=1{,}607$)}} \\
\midrule
Model Variant & Input Domain & RF\tnote{a} & Params & MMACs/s & Full Win.\ ($4{,}165$) & $\text{mAP}@0.5$ & $\text{mAP}@0.75$ ($\Delta$)\tnote{b} & Dur.\ Bias & MAE / Swap \\
\midrule
2D-MelSeg (Unaligned)\tnote{c} & 2D Mel ($-56\text{ ms}$) & 224 ms & 72.2K & 121.6 & 0.5501 / 0.2109 & 0.7706 & 0.2902 (Base) & $+21.3\text{ ms}$ & 16.9 ms / 3.19\% \\
2D-MelSeg (Aligned) & 2D Mel ($0\text{ ms}$) & 224 ms & 72.2K & 121.2 & 0.5618 / 0.2610 & 0.7972$\pm$0.0038 & 0.3721$\pm$0.0386 ($+0.0819^{***}$) & $+15.1\text{ ms}$ & 15.1 ms / 4.16\% \\
2D-MelSegRes (Weighted) & 2D Mel (wtd.\ CE) & 864 ms & 2.07M & 2,690.9 & 0.6862 / 0.3360 & 0.9111$\pm$0.0031 & 0.4449$\pm$0.0606 ($+0.0728^{***}$) & $+18.5\text{ ms}$ & 15.2 ms / 0.90\% \\
2D-MelSegRes (Unweighted) & 2D Mel (unw.\ CE) & 864 ms & 2.07M & 2,690.9 & 0.6290 / 0.3675 & 0.8427$\pm$0.0086 & 0.5119$\pm$0.0117 ($+0.0670^{**}$ vs.\ W) & $-5.6\text{ ms}$ & 12.4 ms / 1.10\% \\
\textbf{2D-MelRes-YOLO} & 2D Mel ($0\text{ ms}$) & 896 ms & 2.08M & 2,603.3 & 0.6688 / 0.4522 & \textbf{0.9202$\pm$0.0127} & \textbf{0.6449$\pm$0.0133} ($\mathbf{+0.1330^{***}}$ vs.\ U) & $+1.9\text{ ms}$ & 11.2 ms / 3.43\% \\
YOLO-1D-Plain (Full Rec.) & 1D Waveform & 435 ms & 2.08M & \textbf{329.0} & 0.6059 / 0.4111 & 0.8530$\pm$0.0145 & 0.6069$\pm$0.0183 ($7.91\times\downarrow$ MACs) & $-5.4\text{ ms}$ & 10.5 ms / 9.55\% \\
\textbf{YOLO-1D-Res (Full Rec.)} & 1D Waveform & 435 ms & 2.08M & \textbf{329.0} & 0.6102 / 0.4076 & 0.8547$\pm$0.0080 & 0.6011$\pm$0.0059 ($+0.0892^{***}$ vs.\ U) & $-4.6\text{ ms}$ & 10.6 ms / 9.41\% \\
\bottomrule
\end{tabular*}
\vspace{3pt}
\begin{tabular*}{\textwidth}{@{\extracolsep{\fill}}lccccccc@{}}
\toprule
\multicolumn{8}{@{}l}{\textbf{Part B: High-IoU Mechanism Dissection --- Loss Weighting, Boundary Shrinkage $\delta_{\text{erode}}^*$, Midpoint Regression \& Grid Quantization}} \\
\midrule
Decoding / Output Variant (3 Seeds) & $\text{mAP}@0.5$ & $\text{mAP}@0.75$ & Fz.\ $F_1@0.75$ & Bias $\Delta d$ ($\Delta s / \Delta e$, ms)\tnote{d} & MAE (ms) & CinC $@0.75$ & $\Delta@0.75$ vs.\ Wtd. \\
\midrule
2D-MelSegRes Weighted: Raw Discrete ($16\text{ ms}$ bins) & 0.9111$\pm$0.0031 & 0.4449$\pm$0.0606 & 0.6175 & $+18.51$ ($-9.6/+8.9$) & 15.2$\pm$1.0 & 0.3773 & Baseline (Wtd.) \\
\quad $+$ Validation Shrinkage ($\delta_{\text{erode}}^*=+6\text{ ms/side}$) & 0.9107$\pm$0.0048 & 0.5857$\pm$0.0077 & 0.7109 & $+6.92$ ($-3.8/+3.1$) & 13.0$\pm$0.5 & --- & $+0.1408$ \\
\quad $+$ Sub-Frame Linear Interpolation & 0.9151$\pm$0.0044 & 0.5122$\pm$0.0455 & 0.6735 & $+12.45$ ($-6.5/+5.9$) & 13.5$\pm$0.8 & --- & $+0.0673$ \\
\quad $+$ Multi-Threshold Connected Decoding & 0.9175$\pm$0.0069 & 0.5404$\pm$0.0417 & 0.6314 & $-7.92$ ($+3.9/-4.0$) & 12.5$\pm$0.6 & 0.5740 & $+0.0955$ \\
\quad \textbf{Weighted Calibrated} ($\tau_p^*=0.40,\,\delta_{\text{erode}}^*=+14\text{ ms}$) & 0.9106$\pm$0.0048 & 0.5920$\pm$0.0204 & 0.7139 & $-0.95$ ($+0.2/-0.7$) & 12.0$\pm$0.3 & 0.5920 & $+0.1471$ \\
\quad Parabolic Peak Center $+$ Mean Duration & 0.9013$\pm$0.0091 & 0.3981$\pm$0.0518 & 0.5577 & $-1.97$ ($-1.1/-3.1$) & 15.6$\pm$1.1 & --- & $-0.0468$ \\
\cmidrule(lr){1-8}
2D-MelSegRes Unweighted: Raw Discrete ($16\text{ ms}$ bins) & 0.8427$\pm$0.0086 & 0.5119$\pm$0.0117 & 0.6549 & $-5.62$ ($+4.6/-1.0$) & 12.4$\pm$0.7 & 0.5409 & $+0.0670^{**}$ \\
\quad \textbf{Unweighted Calibrated} ($\tau_p^*=0.25,\,\delta_{\text{erode}}^*=+8\text{ ms}$) & 0.8959$\pm$0.0066 & 0.5730$\pm$0.0531 & 0.6999 & $+0.46$ ($+1.3/+1.7$) & 12.1$\pm$1.1 & 0.5552 & $+0.1281$ \\
\quad Parabolic Peak Center $+$ Mean Duration & 0.9211$\pm$0.0102 & 0.4624$\pm$0.0428 & 0.6260 & $-2.26$ ($+5.8/+3.6$) & 14.1$\pm$0.6 & --- & $+0.0175$ \\
\cmidrule(lr){1-8}
2D-MelRes-YOLO: Rounded to $16\text{ ms}$ Grid & 0.9180$\pm$0.0103 & 0.6347$\pm$0.0240 & 0.7246 & $+1.85$ ($-2.7/-0.9$) & 11.8$\pm$0.3 & --- & $+0.1898$ \\
\textbf{2D-MelRes-YOLO: Regressed Center $+$ Mean Dur.} & 0.9201$\pm$0.0128 & \textbf{0.6609$\pm$0.0144} & \textbf{0.7403} & $-1.89$ ($-1.0/-2.8$) & 11.4$\pm$0.1 & 0.6160 & $+0.2160^{***}$ \\
\textbf{2D-MelRes-YOLO: Full Continuous Regression} & \textbf{0.9202$\pm$0.0127} & 0.6449$\pm$0.0133 & 0.7313 & $+1.94$ ($-2.9/-1.0$) & 11.2$\pm$0.3 & \textbf{0.6303} & $+0.2000^{***}$ \\
\cmidrule(lr){1-8}
YOLO-1D-Res (Clean): Rounded to $16\text{ ms}$ Grid & 0.9005$\pm$0.0036 & 0.6045$\pm$0.0375 & 0.6860 & $-3.74$ ($+2.2/-1.6$) & 11.2$\pm$0.3 & --- & $+0.1596$ \\
YOLO-1D-Res (Clean): Regressed Center $+$ Mean Dur. & 0.9034$\pm$0.0052 & 0.6547$\pm$0.0098 & 0.7141 & $-1.43$ ($+0.9/-0.5$) & 11.1$\pm$0.2 & --- & $+0.2098^{***}$ \\
\textbf{YOLO-1D-Res (Clean): Full Continuous Regression} & 0.9037$\pm$0.0047 & 0.6322$\pm$0.0210 & 0.7040 & $-3.11$ ($+1.7/-1.4$) & \textbf{10.6$\pm$0.2} & 0.4692 & $+0.1873^{***}$ \\
\bottomrule
\end{tabular*}
\begin{tablenotes}[flushleft]
\scriptsize
\item[a] Analytical temporal receptive field (RF) combining STFT windowing ($128\text{ ms}$ Hann, $16\text{ ms}$ hop) and convolutional stages.
\item[b] Paired 10,000-resample subject-cluster bootstrap significance ($^{**}p<0.01$, $^{***}p<0.001$); W and U denote weighted $[0.4,2,2]$ and unweighted $[1,1,1]$ cross-entropy.
\item[c] Single-seed unaligned 2D baseline with $-56\text{ ms}$ causal framing prior to 3-seed controlled training.
\item[d] Signed duration bias $\Delta d = \text{mean}((\hat{e}-\hat{s})-(e-s))$ and onset/offset biases $(\Delta s, \Delta e)$ at validation-locked thresholds; training class-mean durations are $119.3\text{ ms}$ (S1) and $105.5\text{ ms}$ (S2).
\end{tablenotes}
\end{threeparttable}
\end{table*}

Separating center accuracy from duration accuracy in Table~\ref{tab:paradigm_and_decoding}B exposes the physical reason for this gain. Pairing parabolic probability peaks from weighted or unweighted 2D-MelSegRes with fixed training class-mean durations ($119.3\text{ ms}$ for S1 and $105.5\text{ ms}$ for S2) yields only $0.3981$ and $0.4624$ $\text{mAP}@0.75$. Because valve-closure energy concentrates near onset, frame probability peaks skew away from the geometric midpoint $(s+e)/2$. By contrast, pairing the regressed center $\hat{c}_i$ of 2D-MelRes-YOLO with those exact fixed durations jumps to $0.6609$ on CirCor, beating frame-peak centers by $+0.2628$ and $+0.1985$ ($p < 0.001$), while clean-span YOLO-1D-Res reaches $0.6547$. Learning geometric interval midpoints therefore drives most of the high-IoU gain on uniform pediatric beats. Per-instance log-duration regression $\exp(\rho_i)$ further lowers CirCor boundary MAE from $11.42$ to $11.22\text{ ms}$ and improves zero-shot transfer across diverse heart rates and pathologies on PhysioNet/CinC 2016 from $0.6160$ to $0.6303$. Finally, quantizing continuous bounds onto $16\text{ ms}$ bins drops $\text{mAP}@0.75$ by $0.0102$ in 2D and $0.0277$ in 1D, confirming an additional benefit from sub-grid resolution.

\subsection{Zero-shot cross-center generalization and acoustic-rhythm robustness}
\label{subsec:res_robustness}

Testing all CirCor-trained models zero-shot across the $28{,}161$ strict windows of PhysioNet/CinC 2016 reveals clear divergence between 2D spectrogram and native 1D detectors (Table~\ref{tab:s1s2_dual_regime} and Appendix Table~\ref{tab:subject_and_cinc_subsets}B). Per-recording autocorrelation heart-rate scaling more than doubles classical LR-HSMM $\text{mAP}@0.5$ from $0.1884$ to $0.3853$. Even so, clean-span YOLO-1D-Res beats heart-rate-adapted LR-HSMM by $+0.2342$ in $\text{mAP}@0.5$ and $+0.2606$ in $\text{mAP}@0.75$ ($p < 0.001$), holding a $9.8\text{ ms}$ boundary MAE on matched beats. Across unfamiliar stethoscopes, 2D-MelRes-YOLO generalizes reliably with $0.8461$ $\text{mAP}@0.5$, $0.6303$ $\text{mAP}@0.75$, $10.5\text{ ms}$ MAE, $82.6\%$ recall coverage, and $10.6\%$ $\text{S1}\leftrightarrow\text{S2}$ class swaps. It outperforms weighted segmentation ($0.3773$), unweighted segmentation ($0.5409$; $\Delta = +0.0894$, 95\% CI $[+0.0837, +0.0944]$), and validation-eroded segmentation ($0.5552\text{--}0.5920$; $p < 0.001$ for all). Because Subset~E makes up $67.3\%$ of pooled external windows, Appendix Table~\ref{tab:subject_and_cinc_subsets}B verifies the same $\text{mAP}@0.75$ ranking on two balanced subsets. Across the equal-weight six-center macro-average, 2D-MelRes-YOLO reaches $0.5181$ versus $0.4349$ (unweighted segmentation), $0.4509$ (calibrated segmentation), $0.3707$ (YOLO-1D-Res), and $0.0949$ (adaptive LR-HSMM). Across pooled Subsets~A, B, C, D, and F ($N=9{,}212$), it reaches $0.5258$ versus $0.4349$, $0.4472$, $0.3865$, and $0.0629$. Stratifying all $28{,}161$ external windows by ground-truth heart rate explains why $\text{S1}\leftrightarrow\text{S2}$ swaps stay low in 2D-MelRes-YOLO ($10.6\%$) yet climb to $32.8\%$ in YOLO-1D-Res. With an $896\text{ ms}$ receptive field, 2D-MelRes-YOLO incurs only $3.5\%$ swaps at $\ge 90\text{ bpm}$ and $8.3\%$ at $70\text{--}90\text{ bpm}$, rising to $19.4\%$ below $70\text{ bpm}$ where full cardiac cycles exceed $857\text{ ms}$. By contrast, YOLO-1D-Res ($435\text{ ms}$ receptive field) stays between $31.1\%$ and $35.2\%$ swaps across every heart-rate band due to limited systolic--diastolic context and raw-waveform phase shifts across unfamiliar piezoelectric and electret sensors.

\begin{figure*}[tp]
\centering
\includegraphics[width=\textwidth]{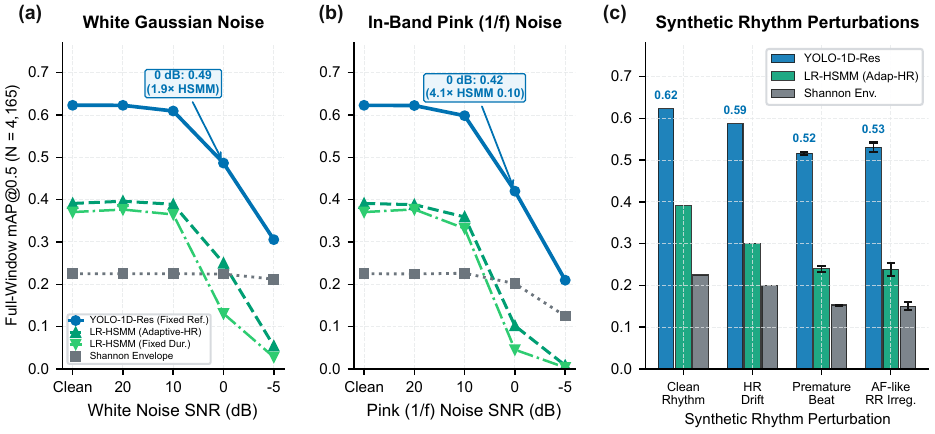}
\caption{Zero-retraining localization stress tests across all $N=4{,}165$ full windows of the 123-subject CirCor cohort under exact 101-point AP, comparing the fixed reference YOLO-1D-Res detector against heart-rate-adapted LR-HSMM, fixed-duration LR-HSMM, and Shannon envelope rules. \textbf{(a)} Additive white Gaussian noise from clean audio down to $-5\text{ dB}$ SNR. \textbf{(b)} In-band pink $1/f$ noise overlapping the $25\text{--}150\text{ Hz}$ valve passband. \textbf{(c)} Synthetic rhythm perturbations comparing clean rhythm and deterministic heart-rate drift against premature beats and synthetic atrial-fibrillation-like RR irregularity ($\text{mean}\pm\text{SD}$ over 5 draws).}
\label{fig:noise_rhythm}
\end{figure*}

Beyond cross-center transfer, Fig.~\ref{fig:noise_rhythm} reports zero-retraining stress tests under additive noise and synthetic arrhythmias across all $4{,}165$ full windows of the 123-subject CirCor cohort. Under white Gaussian noise (Fig.~\ref{fig:noise_rhythm}(a)), YOLO-1D-Res preserves $0.6095$ $\text{mAP}@0.5$ at $10\text{ dB}$ and $0.4864$ at $0\text{ dB}$ ($0.6660$ on strict-union windows), nearly doubling heart-rate-adapted LR-HSMM at $0\text{ dB}$ ($0.2500$). Under in-band pink noise overlapping the $25\text{--}150\text{ Hz}$ valve band (Fig.~\ref{fig:noise_rhythm}(b)), adaptive LR-HSMM collapses to $0.1018$ at $0\text{ dB}$, whereas YOLO-1D-Res maintains $0.4200$, a $4.1\times$ advantage. Under synthetic arrhythmia tests (Fig.~\ref{fig:noise_rhythm}(c)), local grid regression keeps $0.5871$ $\text{mAP}@0.5$ under heart-rate drift, $0.5162$ under premature beats, and $0.5306$ under atrial-fibrillation-like RR irregularity. These scores more than double adaptive LR-HSMM ($0.3010$, $0.2398$, and $0.2380$), because global autocorrelation period estimation breaks down when beat intervals fluctuate erratically.

\subsection{Dual-platform computational efficiency and memory footprint}
\label{subsec:res_edge}

\begin{table*}[tp]
\centering
\begin{threeparttable}
\caption{Dual-platform computational efficiency and memory profile across a desktop workstation (single-core x86 CPU and RTX~A4000 GPU) and an embedded NVIDIA Jetson Orin Nano Super developer kit (25~W).}
\label{tab:dual_platform_efficiency}
\scriptsize
\setlength{\tabcolsep}{1.6pt}
\renewcommand{\arraystretch}{1.15}
\begin{tabular*}{\textwidth}{@{\extracolsep{\fill}}lccccccccc@{}}
\toprule
 & & & \multicolumn{3}{c}{Desktop Workstation (x86 / RTX~A4000)\tnote{b}} & \multicolumn{4}{c}{Embedded Edge: Jetson Orin Nano Super (25~W)\tnote{c}} \\
\cmidrule(lr){4-6} \cmidrule(lr){7-10}
System / Pipeline & FP32 (MiB) & MMACs/s\tnote{a} & CPU Win. & Rec.\ $22.9\text{ s}$ ($\text{ms},\,\text{ms/s}$) & GPU E2E & ARM 1-Core (RTF) & GPU $B{=}1$ & GPU $B{=}32$ & $B{=}32$ Mem.\ (Pure/Tot.)\tnote{d} \\
\midrule
Log-Mel Frontend (STFT+64-Mel) & --- & 0.7 & --- & --- & --- & 0.47 (0.0005) & 0.45 & --- & --- \\
\textbf{YOLO-1D-Basic} (132K Det.) & \textbf{0.50} & \textbf{17.8} & \textbf{1.36} & \textbf{18.9 (0.83, $57.6\times$)} & \textbf{1.01} & \textbf{2.05 (0.0021)} & \textbf{1.22} & \textbf{0.13} & \textbf{12.3 / 12.9} ($38.5\times\downarrow$) \\
YOLO-1D-Plain (2.08M Det.) & 7.93 & 329.0 & 7.62 & --- & 2.09 & \underline{15.80 (0.0158)} & \underline{5.70} & \underline{0.79} & \underline{46.6 / 48.3} ($10.3\times\downarrow$) \\
\textbf{YOLO-1D-Res} (2.08M Det.) & 7.93 & 329.0 & \underline{8.66} & \underline{139.9 (6.11, $7.79\times$)} & 2.09 & 16.05 (0.0161) & 8.30 & 0.86 & \underline{46.6 / 48.3} ($10.3\times\downarrow$) \\
2D-MelSegRes (2.07M Det.) & 7.90 & 2,690.9 & 52.80 & --- & 2.24 & 98.95 (0.0990) & 11.60 & 6.84 & 197.5 / 310.3 ($1.6\times\downarrow$) \\
2D-MelRes-YOLO (2.08M Det.) & 7.92 & 2,603.3 & 51.43 & 1,089.7 (47.59, $1.0\times$) & 2.50 & 93.05 (0.0931) & 11.80 & 7.95 & 197.0 / 496.4 ($1.0\times$ ref.) \\
\cmidrule(lr){1-10}
MurmurMIL (115.5K Probe) & 0.44 & 11.7 & 0.74 & --- & 0.42 (Net) & 1.85 (0.0019) & 1.25 & 0.38 & --- / 21.1 \\
\textbf{Ultra-Light 1D Cascade} & 0.94 & 29.5 & \textbf{2.34} & \textbf{30.6 (1.34, $35.6\times$)} & \textbf{1.43} & \textbf{3.90 (0.0039)} & \textbf{2.47} & \textbf{0.51} & --- / \textbf{21.1} ($23.5\times\downarrow$) \\
\textbf{Full 1D Cascade} (Res+MIL) & 8.37 & 340.7 & 9.40 & 152.2 (6.65, $7.16\times$) & 2.51 & 17.90 (0.0179) & 9.55 & 1.24 & --- / 48.3 ($10.3\times\downarrow$) \\
\bottomrule
\end{tabular*}
\begin{tablenotes}[flushleft]
\scriptsize
\item[a] Multiply--accumulate rate $\text{MMACs/s} = \text{MMACs}_{4\text{s}} / 2.0\text{ s}$ under 50\% sliding-window overlap ($4.0\text{ s}$ window, $2.0\text{ s}$ stride).
\item[b] Median latency over 100 runs ($\text{ms/s}$ of audio). CPU Win.\ filters each window independently; Rec.\ $22.9\text{ s}$ (10 windows) applies $4\text{ kHz}$ conditioning once per recording; GPU E2E measures complete single-window latency from raw $4\text{ kHz}$ CPU audio through device transfer and inference (pure GPU kernel times in Appendix Table~\ref{tab:jetson_edge_detail}).
\item[c] Jetson Orin Nano Super (6-core ARM Cortex-A78AE, Ampere GPU, $3.5\text{ GiB}$ usable unified memory, 25~W); RTF denotes real-time factor.
\item[d] Pure / Total (MiB) separates intrinsic FP32 weight-plus-activation tensor memory ($4.24\times$ 1D-vs-2D reduction) from physical Orin peak GPU memory including convolution workspaces ($6.42\text{--}10.28\times$ reduction).
\end{tablenotes}
\end{threeparttable}
\end{table*}

Table~\ref{tab:dual_platform_efficiency}, Fig.~\ref{fig:paradigm_ladder}(b), and Appendix Table~\ref{tab:jetson_edge_detail} compare compute and memory savings at matched 2.08M-parameter capacity. Removing the 64-bin spectrogram axis cuts multiply--accumulate operations by $7.91\times$, from $2{,}603.3\text{ MMACs/s}$ in 2D-MelRes-YOLO to $329.0\text{ MMACs/s}$ in YOLO-1D-Res and $17.8\text{ MMACs/s}$ in 132K-parameter YOLO-1D-Basic. On one workstation x86 core, buffered window inference accelerates by $5.94\times$ (from $51.43$ to $8.66\text{ ms/s}$ of audio), and single-pass execution across a $22.9\text{ s}$ recording accelerates by $7.79\times$ (from $1{,}089.7$ to $139.9\text{ ms}$). On the desktop RTX~A4000 GPU at batch size $1$, kernel launch and host transfer dominate execution time, keeping pure network latency at $0.50\text{--}1.56\text{ ms/s}$ and end-to-end audio-to-output latency at $1.01\text{--}2.50\text{ ms/s}$ across all five detectors.

On the 25~W Jetson Orin Nano Super platform, lower compute translates directly into edge speed and memory margin. Pinned to a single ARM Cortex-A78AE core at batch size $1$, YOLO-1D-Res runs in $16.05\text{ ms/s}$ versus $93.05\text{ ms/s}$ for 2D-MelRes-YOLO, a $5.80\times$ speedup; YOLO-1D-Basic reaches $2.05\text{ ms/s}$ ($45.4\times$). Six-thread CPU execution actually slows single-window inference from $32.1$ to $99.3\text{ ms}$ because thread-barrier synchronization outweighs computation on short $4\text{ s}$ signals. At batch size $32$ on the Orin Ampere GPU, YOLO-1D-Res runs $9.22\times$ faster than 2D-MelRes-YOLO ($0.86$ vs.\ $7.95\text{ ms/s}$). Memory profiling separates intrinsic FP32 weights and activations from workspace allocations. Intrinsic FP32 tensor memory drops by $4.24\times$ from $197.0\text{ MiB}$ in 2D-MelRes-YOLO to $46.6\text{ MiB}$ in YOLO-1D-Res and $12.3\text{ MiB}$ in YOLO-1D-Basic. Total Orin peak GPU memory including cuDNN workspaces drops by $6.42\text{--}10.28\times$, from $310.3\text{ MiB}$ (2D-MelSegRes) and $496.4\text{ MiB}$ (2D-MelRes-YOLO) down to $48.3\text{ MiB}$ on a board with $3.5\text{ GiB}$ usable unified memory. Appending MurmurMIL adds $0.74\text{ ms/s}$ on x86 and $1.85\text{ ms/s}$ on single-core ARM, keeping the full 1D localization-and-probing cascade at $17.90\text{ ms/s}$ ($0.0179$ real-time factor).

\subsection{Exploratory systolic murmur probing and cross-window post-processing}
\label{subsec:res_murmur}

\begin{figure*}[tp]
\centering
\includegraphics[width=\textwidth]{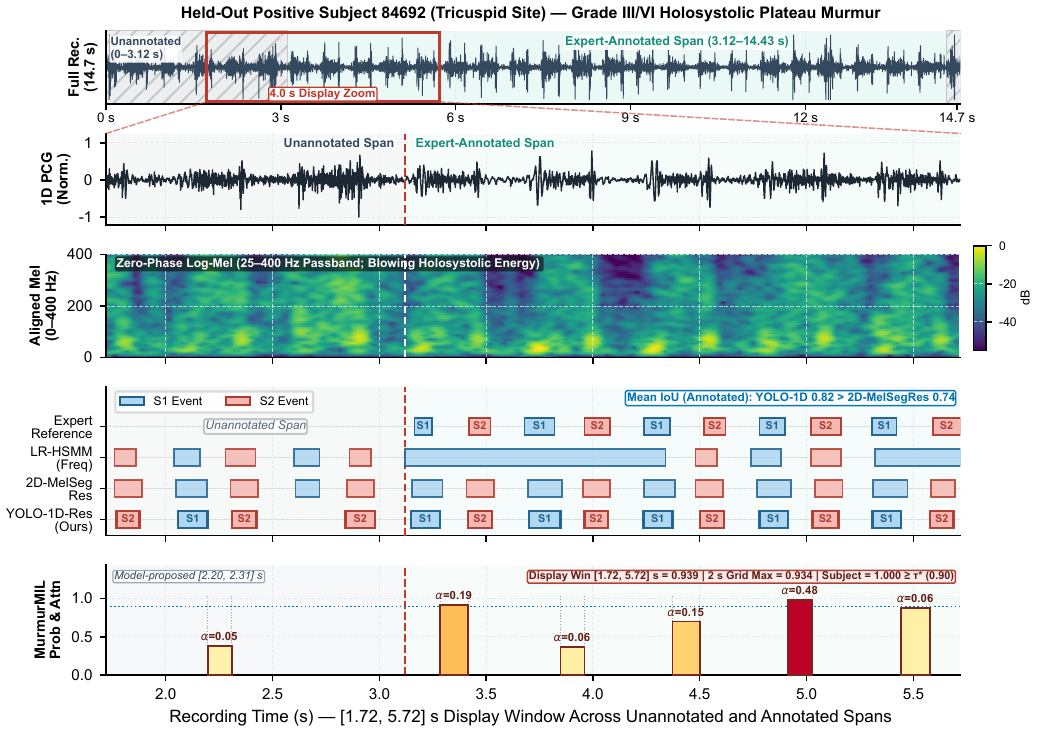}
\caption{Five-track synchronized clinical case study on a held-out tricuspid recording from Subject~84692 in the 109-subject cohort, a pediatric male with a Grade~III/VI holosystolic plateau blowing murmur and abnormal clinical outcome. Track~1 shows the full $14.7\text{ s}$ recording spanning leading unannotated audio over $0\text{--}3.12\text{ s}$, the expert-annotated span over $3.12\text{--}14.43\text{ s}$, and the $4.0\text{ s}$ display window spanning the annotation boundary $[1.72, 5.72]\text{ s}$. Tracks~2 and 3 display the standardized 1~kHz waveform and phase-aligned log-Mel spectrogram across $0\text{--}400\text{ Hz}$. Tracks~4 and 5 show deduplicated S1 and S2 intervals, where annotated mean IoU reaches $0.82$ for YOLO-1D-Res versus $0.74$ for 2D-MelSegRes, and paired systolic MurmurMIL instance probabilities and attention weights, including a model-proposed systolic interval $[2.20, 2.31]\text{ s}$ inside the unannotated span alongside five expert-verified cycles.}
\label{fig:case_study}
\end{figure*}

\begin{table*}[tp]
\centering
\begin{threeparttable}
\caption{Exploratory subject-level systolic murmur screening on the subject-disjoint CirCor cohort (109 subjects: 23 Present, 86 Absent; operating thresholds $\tau_{\text{val}}^*$ locked on 118 validation subjects) alongside the 125-visit retrospective benchmark (3 seeds, non-empty bag pooling).}
\label{tab:murmur_validation}
\scriptsize
\setlength{\tabcolsep}{0.85pt}
\renewcommand{\arraystretch}{1.07}
\begin{tabular*}{\textwidth}{@{\extracolsep{\fill}}llccccccc@{}}
\toprule
 & & \multicolumn{6}{c}{\textbf{Subject-Disjoint Cohort (109 Subjects; Validation $\tau^*$ on 118 Subjects)}} & Retro.\ 125 \\
\cmidrule(lr){3-8} \cmidrule(lr){9-9}
Model / Experimental Track & Instance Source & $\tau^*$ & Test AUC & Se./Sp. & BAcc & $\Delta\text{AUC}$ $[95\%\text{ CI}]$ ($p$)\tnote{a} & $\Delta\text{BAcc}$ $[95\%\text{ CI}]$\tnote{a} & AUC/BAcc \\
\midrule
\multicolumn{9}{@{}l}{\textit{Holistic 2D Spectrogram \& Coupled Multi-Fold Reference Systems}} \\
McDonald et al.~\cite{mcdonald2024parallel}\tnote{b} & 2D Bi-GRU+HSMM (23 s) & 0.04 & 0.9858 & 0.91/0.93 & 0.9216 & 5-fold coupled ref. & --- & 0.9796/0.9000 \\
Holistic 2D MelCNN (23 s) & Unseg.\ Log-Mel (23 s) & 0.46 & 0.9444 & 1.00/0.62 & 0.8081 & $+0.0015$ $[-0.0492,+0.0657]$ ($0.983$) & $-1.64$ $[-12.31,+9.38]$ & 0.9480/0.8550 \\
Holistic 2D MelCNN (12 s) & Span Log-Mel (12 s) & 0.68 & 0.9429 & 0.70/0.95 & 0.8246 & 12 s holistic ref. & --- & 0.9456/0.8300 \\
\midrule
\multicolumn{9}{@{}l}{\textit{1D Systolic MurmurMIL Span-Coverage, Deduplication \& Confidence-Prior Cascades (115,538 Params, 3 Seeds)\tnote{c}}} \\
Expert-Span MIL (12 s) & Expert Systoles (12 s) & 0.74 & 0.8595$\pm$0.0062 & 0.75/0.79 & 0.7722 & Expert 12 s ref. & --- & 0.8672/0.7783 \\
YOLO-1D-Res MIL (12 s) & Auto Systoles (12 s) & 0.76 & 0.8593$\pm$0.0161 & 0.75/0.81 & 0.7819 & $-0.0002$ $[-0.0363,+0.0279]$ ($0.941$) & $+0.97$ $[-3.04,+5.03]$ & 0.8615/0.7850 \\
Cross-Class Dedup.\ (23 s) & Cross-Class (23 s) & 0.95 & 0.8397$\pm$0.0514 & 0.46/0.93 & 0.6951 & Cross-class base & --- & 0.8496/0.6917 \\
\textbf{YOLO-1D-Res Cascade (23 s)} & Class-NMS (23 s) & 0.89 & 0.8788$\pm$0.0233 & 0.67/0.89 & 0.7791 & $+0.0195$ $[-0.0470,+0.0978]$ ($0.629$) & $-0.28$ $[-7.60,+7.16]$ & 0.8845/0.7967 \\
\textbf{YOLO-1D-Res + Prior (23 s)} & Down-Wt.$+\ln c_k$ (23 s) & 0.92 & \textbf{0.8854$\pm$0.0191} & 0.65/0.92 & \textbf{0.7873} & $+0.0066$ $[-0.0007,+0.0153]$ ($0.082$) & $+0.83$ $[-2.09,+3.63]$ & 0.8897/0.7483 \\
YOLO-1D-Res Clean-Det.\ (23 s) & Clean$+\ln c_k$ (23 s) & 0.92 & 0.8726$\pm$0.0459 & 0.57/0.95 & 0.7555 & 3-seed ens.\ AUC = 0.9161 & --- & 0.8713/0.7317 \\
\midrule
\multicolumn{9}{@{}l}{\textit{Capacity-Matched (115,538 Params) Dual-Track Span \& Interval Deconfounding (3 Seeds)}} \\
\textbf{Auto Systolic MIL (23 s)} & YOLO-1D Syst.\ (23 s) & 0.89 & 0.8788$\pm$0.0233 & 0.67/0.89 & 0.7791 & \textbf{$+0.1127^{***}$ $[+0.0466,+0.1856]$ ($<0.001$)} & $+16.32$ $[+7.52,+25.54]$ & 0.8845/0.7967 \\
Uniform 5-Bin Grid MIL (23 s) & $800\text{ ms}$ Grid (23 s) & 0.70 & 0.8692$\pm$0.0250 & 0.77/0.79 & 0.7775 & $+0.0096$ $[-0.0397,+0.0609]$ ($0.728$) & $+0.16$ $[-6.95,+7.16]$ & 0.8705/0.7817 \\
Unmasked Random MIL (23 s) & Random Intv.\ (23 s) & 0.89 & 0.7661$\pm$0.0075 & 0.29/0.94 & 0.6159 & Unmasked random base & --- & 0.7840/0.6483 \\
\cmidrule(lr){1-9}
\textbf{Expert-Span MIL (12 s)} & Expert Systoles (12 s) & 0.74 & 0.8595$\pm$0.0062 & 0.75/0.79 & 0.7722 & $+0.0332$ $[-0.0253,+0.0942]$ ($0.270$) & $+1.41$ $[-4.65,+7.22]$ & 0.8672/0.7783 \\
Uniform 5-Bin Grid MIL (12 s) & $800\text{ ms}$ Grid (12 s) & 0.82 & 0.8268$\pm$0.0045 & 0.65/0.90 & 0.7757 & $+0.0327$ $[-0.0396,+0.1154]$ ($0.403$) & $-0.35$ $[-7.06,+6.71]$ & 0.8315/0.7817 \\
Span-Masked Random (12 s) & Span Random (12 s) & 0.66 & 0.8263$\pm$0.0133 & 0.77/0.75 & 0.7581 & $+0.0602$ $[-0.0348,+0.1443]$ ($0.187$) & $+14.22$ $[+4.62,+23.96]$ & 0.8360/0.7483 \\
\midrule
\multicolumn{9}{@{}l}{\textit{Upstream Localization Paradigm $\to$ Downstream MurmurMIL Cascade Comparison (Full 23 s, 3 Seeds)}} \\
2D-MelSegRes (Wtd.\ Raw)$\to$MIL & Wtd.\ Seg.\ Systoles & 0.84 & 0.8424$\pm$0.0300 & 0.75/0.78 & 0.7683 & 3-seed ens.\ AUC = 0.8797 & --- & 0.8503/0.7700 \\
2D-MelSegRes (Wtd.\ Shr.)$\to$MIL & Wtd.\ Shr.\ Systoles & 0.90 & 0.8364$\pm$0.0253 & 0.61/0.83 & 0.7210 & 3-seed ens.\ AUC = 0.8726 & --- & 0.8397/0.7350 \\
2D-MelSegRes (Unw.\ Raw)$\to$MIL & Unw.\ Seg.\ Systoles & 0.80 & 0.8318$\pm$0.0256 & 0.80/0.75 & 0.7745 & 3-seed ens.\ AUC = 0.8519 & --- & 0.8427/0.7750 \\
2D-MelSegRes (Unw.\ Shr.)$\to$MIL & Unw.\ Shr.\ Systoles & 0.88 & 0.8549$\pm$0.0108 & 0.70/0.80 & 0.7471 & 3-seed ens.\ AUC = 0.8868 & --- & 0.8647/0.7450 \\
2D-MelRes-YOLO $\to$ MIL & 2D Box Syst.\ (23 s) & 0.88 & 0.8684$\pm$0.0234 & 0.57/0.84 & 0.7032 & $+0.0260$ $[-0.0207,+0.0759]$ ($0.276$) & $-6.51$ $[-14.31,+1.21]$ & 0.8700/0.7083 \\
\textbf{YOLO-1D-Res $\to$ MIL} & 1D Box Syst.\ (23 s) & 0.89 & 0.8788$\pm$0.0233 & 0.67/0.89 & 0.7791 & $+0.0364$ $[-0.0054,+0.0853]$ ($0.088$) & $+1.08$ $[-6.44,+8.14]$ & 0.8845/0.7967 \\
\bottomrule
\end{tabular*}
\begin{tablenotes}[flushleft]
\scriptsize
\item[a] Paired 10,000-resample subject-cluster percentile bootstrap 95\% CIs and two-sided empirical $p$-values on the 109-subject cohort; $\Delta\text{BAcc}$ is in percentage points (pp). In the deconfounding block, Uniform 5-Bin Grid is compared with Auto Systolic MIL (23 s) and Expert-Span MIL (12 s), while Span-Masked Random (12 s) is compared with Unmasked Random (23 s).
\item[b] Out-of-fold predictions from McDonald et al.~\cite{mcdonald2024parallel} evaluated on the identical 118-validation / 109-test subjects and 129-validation / 125-test visits.
\item[c] Single-seed reference cascades are detailed in Appendix Table~\ref{tab:postproc_ablation} ($0.8852$ AUC class-aware NMS; $0.8994$ AUC with confidence prior).
\end{tablenotes}
\end{threeparttable}
\end{table*}

\begin{figure*}[tp]
\centering
\includegraphics[width=\textwidth]{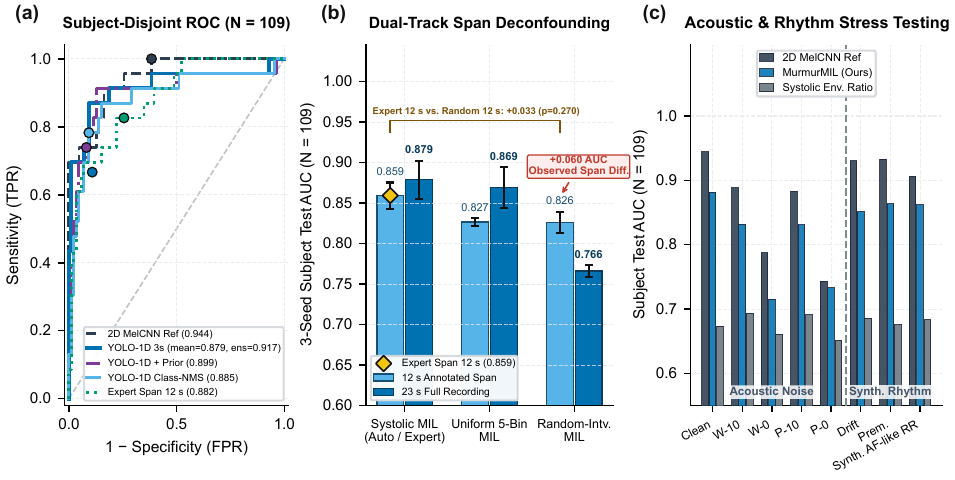}
\caption{Exploratory subject-level systolic murmur probing on the 109-subject CirCor cohort (23 Present, 86 Absent; validation $\tau^*$ locked on 118 subjects, non-empty bag pooling). \textbf{(a)} Subject-level ROC curves comparing whole-recording 2D MelCNN reference predictions against 3-seed and single-seed 1D systolic MIL cascades. \textbf{(b)} Capacity-matched 115,538-parameter 3-seed dual-track comparison across $\sim$12~s expert-annotated spans and $\sim$23~s full recordings. \textbf{(c)} Subject-level murmur AUC under additive white and pink noise and synthetic rhythm perturbations.}
\label{fig:murmur_validation}
\end{figure*}

Figure~\ref{fig:case_study} illustrates the end-to-end 1D cascade on a held-out tricuspid recording from Subject~84692. Because loud holosystolic murmur energy spans the interval between S1 and S2 across $25\text{--}400\text{ Hz}$, envelope-based LR-HSMM merges consecutive beats into multi-second states, whereas YOLO-1D-Res resolves individual S1 and S2 intervals across both unannotated and annotated regions. On the 109-subject cohort (Table~\ref{tab:murmur_validation} and Fig.~\ref{fig:murmur_validation}(a)), high-capacity whole-recording 2D spectrogram models set the upper reference: five-fold coupled Bi-GRU--HSMM~\cite{mcdonald2024parallel} reaches $0.9858$ AUC and unsegmented 2D MelCNN reaches $0.9444$ AUC by exploiting full-cycle spectral envelopes and valve intensities. Within lightweight 115.5K-parameter 1D systolic probing, 3-seed YOLO-1D-Res MIL restricted to $\sim$12~s annotated spans matches Expert-Span MIL using clinician boundaries ($0.8593$ vs.\ $0.8595$ AUC, $p = 0.941$). Extending class-aware NMS across full $\sim$23~s recordings lifts 3-seed YOLO-1D-Res Cascade scores to $0.8788$ AUC and $0.7791$ balanced accuracy, with a 3-seed ensemble AUC of $0.9166$. Incorporating the zero-retraining boundary-confidence log-prior of Eq.~\eqref{eq:conf_prior} raises performance to $0.8854$ mean AUC and $0.7873$ balanced accuracy.

Capacity-matched 115,538-parameter controls separate the contributions of recording coverage and systolic alignment (Table~\ref{tab:murmur_validation} and Fig.~\ref{fig:murmur_validation}(b)). On full 23~s recordings, 3-seed Auto Systolic MIL outperforms Unmasked Random MIL ($0.7661$ AUC, $0.6159$ BAcc) by $\Delta\text{AUC} = +0.1127$ (95\% CI $[+0.0466, +0.1856]$) and $\Delta\text{BAcc} = +16.32\text{ pp}$ (95\% CI $[+7.52, +25.54]$, $p < 0.001$ for both). Restricting random intervals to physiologist-selected 12~s spans lifts random-bag scores to $0.8263$ AUC and $0.7581$ BAcc, a $+14.22\text{ pp}$ balanced-accuracy gain over unmasked 23~s random bags ($p = 0.004$) because clinician-selected spans cover cleaner auscultation segments. Within those 12~s spans, Expert-Span MIL holds a non-significant $+0.0332$ AUC edge over span-masked random intervals ($p = 0.270$). On full 23~s recordings, Auto Systolic MIL matches Uniform 5-Bin Grid MIL in mean AUC ($0.8788$ vs.\ $0.8692$, $p = 0.728$; $0.9166$ vs.\ $0.8751$ 3-seed ensemble AUC) while restricting attribution to physiological systolic intervals rather than arbitrary $800\text{ ms}$ chunks. Under noise and synthetic rhythm stress across the 109 subjects (Fig.~\ref{fig:murmur_validation}(c)), MurmurMIL keeps $0.8316$ and $0.7154$ AUC at $10$ and $0\text{ dB}$ white noise and $0.8509\text{--}0.8635$ across heart-rate drift, premature beats, and atrial-fibrillation-like RR irregularity.

Pairing different upstream detectors with the identical 3-seed MurmurMIL probe across full 23~s recordings exposes a consistent ranking (bottom of Table~\ref{tab:murmur_validation}). Subject AUC rises from raw unweighted and weighted 2D-MelSegRes ($0.8318$ and $0.8424$) through calibrated unweighted segmentation ($0.8549$) to continuous interval regression with 2D-MelRes-YOLO ($0.8684$) and YOLO-1D-Res ($0.8788$), peaking at $0.8854$ with confidence priors. Appendix Table~\ref{tab:postproc_ablation} further evaluates cross-window deduplication and rhythm post-processing rules. On 3-seed cascades, score-sorted class-aware NMS outperforms center-sorted cross-class deduplication ($0.8397$ AUC, $0.6951$ BAcc) by $+8.40\text{ pp}$ in balanced accuracy (95\% CI $[+3.69, +13.34]$, $p < 0.001$). On the fixed reference detector, it lowers empty test windows from $4.1\%$ to $1.4\%$, yielding $0.8852$ AUC and $0.8448$ BAcc. Conversely, isolated-beat removal nearly triples empty windows from $62$ to $183$ and drops AUC to $0.8478$ by discarding valid S1 and S2 anchors when intense holosystolic murmurs mask adjacent beats.

\subsection{Sensitivity of downstream murmur screening to upstream boundary errors}
\label{subsec:res_error_laws}

\begin{figure*}[tp]
\centering
\includegraphics[width=\textwidth]{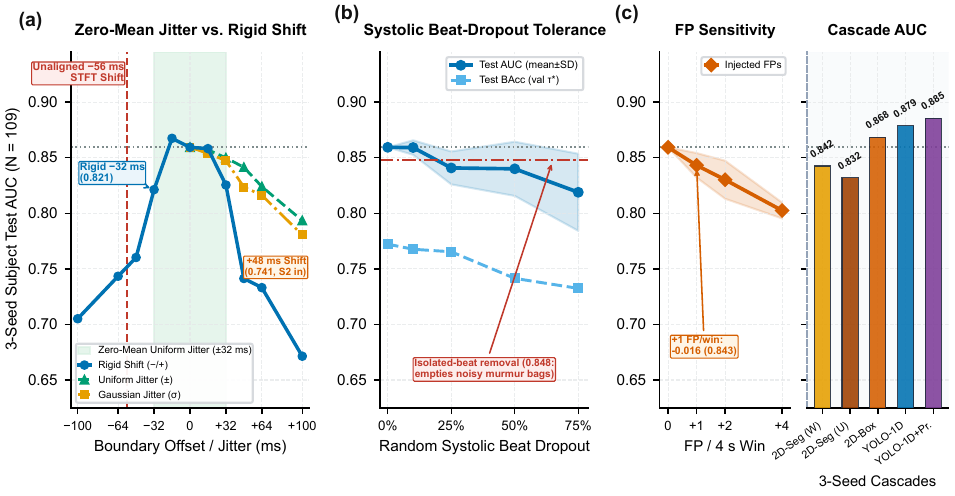}
\caption{Upstream boundary perturbation sensitivity of 3-seed Expert-Span MurmurMIL ($0.8593$ unperturbed baseline, non-empty bag pooling, validation $\tau^*$ locked on 118 subjects) across the 109-subject cohort. \textbf{(a)} Zero-mean uniform and Gaussian boundary jitter contrasted against deterministic rigid phase shifts. \textbf{(b)} Random systolic beat-dropout tolerance versus the horizontal reference for isolated-beat removal, which empties noisy murmur windows. \textbf{(c)} Sensitivity to injected false-positive non-systolic intervals per 4.0~s window and 3-seed upstream-to-downstream cascade AUCs.}
\label{fig:error_laws}
\end{figure*}

\begin{table*}[tp]
\centering
\begin{threeparttable}
\caption{Sensitivity of downstream systolic murmur screening (3-seed Expert-Span MurmurMIL; single-seed reference alongside) to controlled upstream boundary jitter, rigid phase shifts, beat dropout, and false-positive non-systolic intervals on the 109-subject cohort ($\tau_{\text{val}}^*$ locked on 118 validation subjects).}
\label{tab:error_propagation}
\scriptsize
\setlength{\tabcolsep}{2.8pt}
\renewcommand{\arraystretch}{1.16}
\begin{tabular*}{\textwidth}{@{\extracolsep{\fill}}llccccl@{}}
\toprule
Perturbation Regime & Perturbation Magnitude\tnote{a} & 3-Seed AUC & $\Delta\text{AUC}$ & 3-Seed BAcc & Ref.\ AUC & Acoustic Effect on Systolic Bag Pooling \\
\midrule
Unperturbed Baseline & Expert Reference ($0\text{ ms}$) & 0.8593 & --- & 0.7722 & 0.8817 & Clean 12~s systolic baseline ($N=109$ subjects) \\
\cmidrule(lr){1-7}
Zero-Mean Jitter & Uniform $\mathcal{U}[-16,+16]\text{ ms}$ & 0.8571$\pm$0.0111 & $-0.0022$ & 0.7739 & 0.8829 & Single-grid ($16\text{ ms}$) random jitter causes minimal loss \\
Zero-Mean Jitter & \textbf{Uniform $\mathcal{U}[-32,+32]\text{ ms}$} & 0.8498$\pm$0.0078 & $-0.0095$ & 0.7654 & 0.8877 & Stable plateau spanning $\sim 11\text{ ms}$ interval-regression MAE \\
Zero-Mean Jitter & Gaussian $\sigma = 32\text{ ms}$ & 0.8473$\pm$0.0198 & $-0.0120$ & 0.7596 & 0.8644 & Unbounded $>48\text{ ms}$ tails occasionally admit valve energy \\
Zero-Mean Jitter & Uniform $\mathcal{U}[-100,+100]\text{ ms}$ & 0.7934$\pm$0.0172 & $-0.0659$ & 0.6995 & 0.7800 & Loose $\pm 100\text{ ms}$ tolerance degrades systolic discriminability \\
\cmidrule(lr){1-7}
Rigid Phase Shift & Shift $-32\text{ ms}$ & 0.8212 & $-0.0381$ & 0.7329 & 0.8306 & Early translation encroaches on S1 valve-closure tail \\
Rigid Phase Shift & Shift $+32\text{ ms}$ & 0.8254 & $-0.0339$ & 0.7494 & 0.8726 & Upper margin before aortic/pulmonic S2 onset \\
Rigid Phase Shift & \textbf{Shift $+48\text{ ms}$} & 0.7413 & $-0.1180$ & 0.7050 & 0.7457 & Sharp drop as high-energy S2 closure enters systolic ROI \\
Rigid Phase Shift & Shift $-48\text{ ms}$ & 0.7602 & $-0.0991$ & 0.6448 & 0.7993 & Mirrors penalty of unaligned $-56\text{ ms}$ causal framing \\
\cmidrule(lr){1-7}
Missed Systoles & Random Dropout $25\%$ & 0.8407$\pm$0.0148 & $-0.0186$ & 0.7653 & 0.8652 & Multi-beat redundancy absorbs random missed cycles \\
Missed Systoles & \textbf{Random Dropout $50\%$} & 0.8399$\pm$0.0244 & $-0.0194$ & 0.7414 & 0.8518 & Surviving beats sustain detection unless bags are emptied \\
Missed Systoles & Random Dropout $75\%$ & 0.8188$\pm$0.0347 & $-0.0405$ & 0.7324 & 0.8169 & Gradual decline when retaining one quarter of beats \\
\cmidrule(lr){1-7}
False-Positive Intervals & \textbf{Inject $+1$ FP / window} & 0.8431$\pm$0.0110 & $-0.0162$ & 0.7673 & 0.8359 & Single non-systolic segment perturbs attention pooling \\
False-Positive Intervals & Inject $+2$ FPs / window & 0.8301$\pm$0.0171 & $-0.0292$ & 0.7489 & 0.8398 & Highlights benefit of high-IoU precision \& class-aware NMS \\
False-Positive Intervals & Inject $+4$ FPs / window & 0.8024$\pm$0.0071 & $-0.0569$ & 0.7383 & 0.8032 & Valve thumps and artifacts dominate unweighted bags \\
\bottomrule
\end{tabular*}
\begin{tablenotes}[flushleft]
\scriptsize
\item[a] Stochastic perturbations report $\text{mean}\pm\text{SD}$ across five Monte Carlo draws averaged over the three deterministic Expert-Span MurmurMIL seeds ($s\in\{42,43,44\}$) under non-empty window pooling ($K_w > 0$); rigid shifts translate all annotated systolic intervals deterministically.
\end{tablenotes}
\end{threeparttable}
\end{table*}

Controlled perturbations of expert systolic intervals in Fig.~\ref{fig:error_laws} and Table~\ref{tab:error_propagation} explain why $\sim$10~ms unbiased interval regression preserves murmur detection while coarse or biased bounds degrade it. Under independent zero-mean uniform jitter (Fig.~\ref{fig:error_laws}(a)), 3-seed MurmurMIL stays stable across $\mathcal{U}[-16, +16]\text{ ms}$ ($0.8571$ AUC, $\Delta = -0.0022$) and $\mathcal{U}[-32, +32]\text{ ms}$ ($0.8498$ AUC, $\Delta = -0.0095$) relative to the $0.8593$ unperturbed baseline. Because our 1D and 2D interval regressors achieve $10.6\text{--}11.2\text{ ms}$ MAE with near-zero bias, their errors stay well inside this $\pm 32\text{ ms}$ plateau. Widening uniform jitter to the $\pm 100\text{ ms}$ tolerance common in classical segmentation drops AUC by $-0.0659$ to $0.7934$. Deterministic rigid phase shifts hurt much faster than zero-mean jitter. Shifting systolic intervals by $-32\text{ ms}$ reduces AUC to $0.8212$ ($\Delta = -0.0381$) as S1 closure tails leak into systole. Larger shifts drop AUC to $0.7413$ at $+48\text{ ms}$ ($\Delta = -0.1180$) and $0.7602$ at $-48\text{ ms}$ once loud S2 valve closures enter the pooled region, matching the damage caused by unaligned $-56\text{ ms}$ causal STFT framing.

Beat-dropout and false-positive injection tests in Fig.~\ref{fig:error_laws}(b,c) reveal an asymmetric recall--precision sensitivity in multi-cycle MIL. Randomly dropping $25\%$ or $50\%$ of systolic intervals under non-empty bag pooling cuts 3-seed AUC by less than $0.020$ ($0.8407$ and $0.8399$), and dropping $75\%$ of beats still leaves $0.8188$ AUC. Persistent valvular murmurs recur across successive cycles, so missing some beats causes little harm provided positive windows are not emptied. By contrast, injecting just $+1$, $+2$, or $+4$ spurious non-systolic intervals per $4.0\text{ s}$ window lowers 3-seed AUC monotonically to $0.8431$ ($\Delta = -0.0162$), $0.8301$, and $0.8024$ ($\Delta = -0.0569$). Valve-closure thumps or friction artifacts admitted as candidate systoles dominate softmax attention and max-window pooling. This vulnerability aligns with the empirical cascade progression from raw 2D segmentation ($0.8318\text{--}0.8424$) to continuous 2D and 1D interval regression ($0.8684\text{--}0.8854$).

\section{Discussion}
\label{sec:discussion}

\subsection{Why continuous interval regression outperforms calibrated frame segmentation}
\label{subsec:disc_points_segments}

Evaluating unweighted cross-entropy and validation-locked boundary erosion against matched continuous interval regression resolves a central question in PCG segmentation: high-IoU boundary loss is not merely a side effect of foreground class weighting. Upweighting S1 and S2 frames dilates predicted intervals outward by $+18.51\text{ ms}$ on CirCor. Unweighted cross-entropy eliminates that dilation, yet forfeits substantial recall at $\text{IoU} \ge 0.50$. Even after post-hoc calibration of sub-frame thresholds and symmetric erosion lowers mean bias below $1\text{ ms}$, a $5.3\text{--}7.2$ point $\text{mAP}@0.75$ deficit persists below 2D-MelRes-YOLO on both CirCor and PhysioNet/CinC 2016. Separating midpoint accuracy from duration accuracy exposes the acoustic cause. Within S1 and S2 transients, mechanical valve closure concentrates acoustic energy toward event onset, followed by weaker reverberation that shifts frame probability peaks away from the geometric center $(s+e)/2$. Frame classifiers train each $16\text{ ms}$ bin independently without direct coordinate supervision. By contrast, Smooth-$L_1$ center-offset regression anchors predictions directly to geometric midpoints, while instance log-duration regression adapts widths across variable adult and pathological heart rates without iterative test-time optimization~\cite{zhang2026topseg} or auxiliary ECG fiducials~\cite{somarathne2026dual}.

\subsection{Partial-span auditing and complementary 1D-versus-2D inductive biases}
\label{subsec:disc_partial_span}

Enforcing strict natural-subject isolation across training, validation threshold calibration, and testing eliminates repeat-visit leakage across screening campaigns. Pairing CirCor unannotated-span masking with our 2,753-recording CinC 2016 missing-label simulation shows that more than nine-tenths of apparent full-recording false positives in partially labeled repositories are genuine heartbeats outside expert-annotated segments. On this multi-center benchmark, zero-shot transfer to PhysioNet/CinC 2016 highlights clear engineering complementarity between 2D spectrogram and native 1D waveform detectors. Pairing an $896\text{ ms}$ receptive field with log-Mel magnitude invariance to transducer polarity enables 2D-MelRes-YOLO to span complete S1--systole--S2--diastole cycles down to $\sim$67~bpm and keep $\text{S1}\leftrightarrow\text{S2}$ swaps low across six clinical centers. Conversely, native YOLO-1D-Res maintains sub-$10\text{ ms}$ boundary precision on matched beats and outperforms heart-rate-adapted LR-HSMM without an STFT frontend. However, swaps increase when slow adult cycles exceed its $435\text{ ms}$ receptive field and unseen piezoelectric or electret stethoscopes alter raw waveform phase and spectral tilt. Expanding 1D receptive fields beyond $900\text{ ms}$ via dilated residual stages and training with random finite-impulse-response transducer coloration and polarity-inversion augmentations provide practical remedies for cross-sensor 1D deployment.

\subsection{Implications of boundary sensitivity for edge auscultation cascades}
\label{subsec:disc_niche}

We treat MurmurMIL strictly as an exploratory physiological probe rather than a substitute for high-capacity multi-fold spectrogram classifiers~\cite{lu2022hearheart,mcdonald2024parallel}. On the 109-subject cohort, our lightweight 1D systolic probe trails whole-recording 2D MelCNN and five-fold coupled Bi-GRU--HSMM baselines for three concrete reasons: systolic-only pooling excludes diastolic murmurs and S1/S2 intensity cues, raw 1D waveforms lack high-frequency log-Mel dynamic-range compression, and single-split evaluation omits five-fold ensembling. Moreover, with $23$ positive test subjects, small differences within expert spans between systolic intervals, uniform grids, and span-masked random segments remain statistically underpowered. Even so, connecting upstream interval localization to downstream systolic MIL yields clear guidance for edge stethoscopes. Downstream bag pooling tolerates zero-mean random boundary jitter up to $\pm 32\text{ ms}$ and moderate beat dropout, yet degrades rapidly once rigid phase offsets reach $32\text{--}48\text{ ms}$ or false non-systolic segments enter a window. Edge cascades should therefore prioritize zero-phase filtering, unbiased geometric boundary regression, and class-aware NMS over aggressive heuristic beat pruning. On embedded platforms such as the 25~W Jetson Orin Nano Super, combining native 1D localization with systolic MIL delivers cycle-resolved attribution with large reductions in compute, single-core ARM latency, and GPU memory.

\subsection{Limitations and future work}
\label{subsec:disc_limitations}

Four limitations suggest clear directions for future work. First, extending native 1D receptive fields beyond $900\text{ ms}$ and adding physics-informed transducer frequency-response and polarity augmentations are needed to close the cross-sensor $\text{S1}\leftrightarrow\text{S2}$ swap gap relative to 2D-MelRes-YOLO in slow-rate adult cohorts. Second, our subject-disjoint binary murmur test set includes only $23$ positive subjects (with one isolated diastolic murmur) and excludes unknown-quality triage recordings; larger multi-center cohorts with parallel systolic ($e_{\text{S1}} \to s_{\text{S2}}$) and diastolic ($e_{\text{S2}} \to s_{\text{S1,next}}$) pooling branches are needed to evaluate full screening parity. Third, clinical simultaneous ECG--PCG arrhythmia registries~\cite{kazemnejad2024simultaneous} should complement our synthetic rhythm tests, and full subject identifiers for Subset~E of CinC 2016 would tighten external cluster inference. Finally, 8-bit integer quantization paired with low-group-delay causal filtering would enable continuous low-power streaming on microcontroller-based digital stethoscopes.

\section{Conclusion}
\label{sec:conclusion}

This study evaluated standalone, anchor-free continuous heart sound interval localization across native 1D waveforms and phase-aligned 2D log-Mel spectrograms on a cross-stage subject-disjoint CirCor cohort and zero-shot across 2,863 PhysioNet/CinC 2016 recordings. Regressing geometric interval midpoints and log-durations directly outperformed class-weighted, unweighted, and validation-calibrated 2D frame segmentation under strict $\text{IoU} \ge 0.75$. Strict-union auditing and simulated partial-span masking further demonstrated that apparent full-recording false positives in partially annotated datasets arise mainly from genuine heartbeats in unannotated spans. Across external stethoscopes and edge hardware, 2D-MelRes-YOLO and native YOLO-1D-Res provide clear engineering complementarity: the 2D spectrogram detector offers stronger cross-sensor and slow-heart-rate class invariance, whereas the STFT-free 1D detector keeps $\sim$10~ms boundary precision while reducing multiply--accumulate operations by $7.91\times$, accelerating single-core Orin ARM inference by $5.80\times$, and compressing intrinsic tensor memory by $4.24\times$. Coupling localized systolic intervals with our exploratory MurmurMIL probe confirmed that $\sim$10~ms unbiased interval regression fits comfortably within the $\pm 32\text{ ms}$ zero-mean jitter tolerance of downstream systolic pooling while avoiding the sharp drop caused by systematic phase offsets and false non-systolic intervals.

\section*{CRediT authorship contribution statement}
\textbf{Aolin Zhou:} Conceptualization, Methodology, Software, Validation, Formal analysis, Investigation, Data curation, Visualization, Writing -- original draft, Writing -- review \& editing. \textbf{Hanyu Deng:} Supervision, Conceptualization, Project administration, Writing -- review \& editing.

\section*{Declaration of competing interest}
The authors declare no known competing financial interests or personal relationships that could have appeared to influence the work reported in this paper.

\section*{Ethics statement}
This study analyzed retrospectively collected, fully de-identified human phonocardiogram recordings from two open-access PhysioNet repositories: the CirCor DigiScope Dataset v1.0.3~\cite{oliveira2022circor} and the PhysioNet/CinC Challenge 2016 Database~\cite{liu2016open}, both collected under institutional ethical approvals with informed consent. No new human or animal subjects were recruited; separate local ethical review was waived.

\section*{Acknowledgments}
This work was supported in part by the Guangdong Engineering Technology Center of Regular Universities (Grant No.~2021GCZX001). The authors also thank the curators of the CirCor DigiScope Phonocardiogram Dataset and the PhysioNet/CinC Challenge 2016 Database for making the recordings publicly available.

\section*{Data and code availability}
Both the CirCor DigiScope Dataset (\url{https://physionet.org/content/circor-heart-sound/1.0.3/}) and the PhysioNet/CinC 2016 Database (\url{https://physionet.org/content/challenge-2016/1.0.0/}) are publicly accessible via PhysioNet. The custom implementation and evaluation scripts are not publicly released at this time; all methodological details, architectural parameters, and subject-disjoint cohort construction procedures are documented in this article to support independent reproduction, and reasonable inquiries may be directed to the corresponding author.

\bibliographystyle{elsarticle-num}
\bibliography{references}

\appendix
\section{Supplementary hardware, cohort, external center, and post-processing audits}
\label{app:jetson_detail}
\setcounter{table}{0}
\renewcommand{\thetable}{A.\arabic{table}}
\renewcommand{\theHtable}{A.\arabic{table}}

Table~\ref{tab:jetson_edge_detail} reports single-window runtimes, pure GPU kernel versus full end-to-end workstation latencies, single-core versus six-core ARM CPU scaling, and intrinsic versus workspace-inclusive GPU memory. Table~\ref{tab:subject_and_cinc_subsets} compares the subject-disjoint CirCor benchmark against the retrospective visit split and single-seed reference checkpoints in Part~A, and lists per-center, equal-weight six-center macro-average, Subset~E exclusion, and simulated $52.50\%$ partial-span results on PhysioNet/CinC 2016 in Part~B. Table~\ref{tab:postproc_ablation} presents the full $2 \times 6$ cross-window deduplication and rhythm post-processing grid together with zero-retraining boundary-confidence log-prior variants on the 109-subject murmur cohort.

\begin{table*}[tp]
\centering
\begin{threeparttable}
\caption{Supplementary single-window latencies, pure GPU kernel versus end-to-end execution times, multi-thread CPU scaling, and memory breakdown across the desktop workstation and NVIDIA Jetson Orin Nano Super developer kit (25~W).}
\label{tab:jetson_edge_detail}
\scriptsize
\setlength{\tabcolsep}{1.4pt}
\renewcommand{\arraystretch}{1.15}
\begin{tabular*}{\textwidth}{@{\extracolsep{\fill}}lccccccccc@{}}
\toprule
 & & & \multicolumn{2}{c}{Workstation ($\text{ms/s}$)\tnote{c}} & \multicolumn{3}{c}{Jetson Orin $4.0\text{ s}$ Window ($\text{ms}$)\tnote{a}} & \multicolumn{2}{c}{Jetson Rate \& $B{=}32$ Memory\tnote{b}} \\
\cmidrule(lr){4-5} \cmidrule(lr){6-8} \cmidrule(lr){9-10}
Module / Cascade & Params & MFLOPs (MMAC/s) & x86 1-Core & A4000 Net/E2E & ARM 1-Core & ARM 6-Core & GPU $B{=}1/32$ & ARM / GPU-$B32$ & Pure / Total (MiB) \\
\midrule
Log-Mel Frontend (STFT+64-Mel) & 0 & 2.8 (0.7) & --- & --- & 0.94 & 4.55 & 0.89 / --- & 0.47 / --- & --- \\
\textbf{YOLO-1D-Basic} & \textbf{131.9K} & \textbf{71.2 (17.8)} & \textbf{1.36} & \textbf{0.50 / 1.01} & \textbf{4.1} & \textbf{15.8} & \textbf{2.44 / 8.36} & \textbf{2.05 / 0.13} & \textbf{12.3 / 12.9} ($38.5\times\downarrow$) \\
YOLO-1D-Plain & 2.08M & 1,316 (329.0) & 7.62 & 1.52 / 2.09 & \underline{31.6} & \underline{79.1} & \underline{11.4 / 50.6} & \underline{15.80 / 0.79} & \underline{46.6 / 48.3} ($10.3\times\downarrow$) \\
\textbf{YOLO-1D-Res} & 2.08M & 1,316 (329.0) & \underline{8.66} & 1.54 / 2.09 & 32.1 & 99.3 & 16.6 / 55.2 & 16.05 / 0.86 & \underline{46.6 / 48.3} ($10.3\times\downarrow$) \\
MurmurMIL (Probe) & 115.5K & 46.6 (11.7) & 0.74 & 0.42 / --- & 3.7 & 11.5 & 2.5 / 24.4 & 1.85 / 0.38 & --- / 21.1 \\
\midrule
2D-MelSegRes & 2.07M & 10,763 (2,690.9) & 52.80 & 1.35 / 2.24 & 197.9 & 229.5 & 23.2 / 437.5 & 98.95 / 6.84 & 197.5 / 310.3 ($1.6\times\downarrow$) \\
2D-MelRes-YOLO & 2.08M & 10,413 (2,603.3) & 51.43 & 1.56 / 2.50 & 186.1 & 356.4 & 23.6 / 508.7 & 93.05 / 7.95 & 197.0 / 496.4 ($1.0\times$ ref.) \\
\midrule
\textbf{Ultra-Light 1D (Basic+MIL)} & \textbf{247.5K} & \textbf{117.8 (29.5)} & \textbf{2.34} & \textbf{0.92 / 1.43} & \textbf{7.8} & \textbf{27.3} & \textbf{4.94 / 32.8} & \textbf{3.90 / 0.51} & --- / \textbf{21.1} ($23.5\times\downarrow$) \\
\textbf{Full 1D (Res+MIL)} & 2.19M & 1,363 (340.7) & 9.40 & 1.96 / 2.51 & 35.8 & 110.8 & 19.1 / 79.6 & 17.90 / 1.24 & --- / 48.3 ($10.3\times\downarrow$) \\
\bottomrule
\end{tabular*}
\begin{tablenotes}[flushleft]
\scriptsize
\item[a] Single-window ($4.0\text{ s}$) latency in ms on Jetson Orin Nano Super (25~W). At $B=1$, 6-core thread-pool barrier overhead exceeds parallel compute gains on short $4\text{ s}$ signals ($32.1\to 99.3\text{ ms}$), making pinned single-core execution faster while leaving five cores free.
\item[b] Buffered rate ($\text{ms/s}$) under $2.0\text{ s}$ stride ($T_{B=1}/2.0$ and $T_{B=32}/64.0$). Pure denotes intrinsic FP32 weight-plus-activation memory without convolution workspaces; Orin Tot.\ denotes physical Orin total GPU memory including convolution workspaces.
\item[c] A4000 Net / E2E separates pure GPU network kernel time from complete end-to-end latency starting from raw $4\text{ kHz}$ CPU audio ($B=1$, median over 100 runs).
\end{tablenotes}
\end{threeparttable}
\end{table*}

\begin{table*}[tp]
\centering
\begin{threeparttable}
\caption{Subject-disjoint primary cohort versus retrospective visit-split comparison and single-seed reference checkpoints on CirCor (Part~A), alongside per-center, equal-weight 6-center macro-average, and Subset~E exclusion results on PhysioNet/CinC 2016 (Part~B).}
\label{tab:subject_and_cinc_subsets}
\scriptsize
\setlength{\tabcolsep}{1.4pt}
\renewcommand{\arraystretch}{1.14}
\begin{tabular*}{\textwidth}{@{\extracolsep{\fill}}lcclcc@{}}
\toprule
\multicolumn{6}{@{}l}{\textbf{Part A: CirCor Subject-Disjoint Cohort vs.\ Retrospective Visit Split ($\Delta = \text{Subject-Disjoint} - \text{Retrospective}$) \& Reference Checkpoints\tnote{a}}} \\
\midrule
\multicolumn{3}{@{}l}{\textit{S1/S2 Strict Union: 123 Subjects ($1{,}607$) vs.\ 141 Visits ($1{,}794$)}} & \multicolumn{3}{l}{\textit{Murmur Screening: 109 Subjects vs.\ 125 Visits (Re-Locked Val.\ $\tau^*$)}} \\
\cmidrule(lr){1-3} \cmidrule(lr){4-6}
Detector Model & $\text{mAP}@0.5$ ($\Delta$) & $\text{mAP}@0.75$ ($\Delta$) & Murmur Pipeline & Test AUC ($\Delta$) & Test BAcc ($\Delta$ pp) \\
\midrule
LR-HSMM (Adaptive-HR) & 0.6242 ($-0.0067$) & 0.1893 ($-0.0033$) & Holistic 2D MelCNN (23 s) & 0.9444 ($-0.0036$) & 0.8081 ($-4.69$ pp) \\
YOLO-1D-Basic (132K, 1-seed) & 0.7951 ($-0.0019$) & 0.5237 ($-0.0068$) & Ultra-Light Basic $\to$ MIL (1-seed) & 0.8281 ($-0.0135$) & 0.6375 ($-6.25$ pp) \\
YOLO-1D-Res (1-seed ref.) & 0.8618 ($-0.0013$) & 0.6274 ($-0.0098$) & Class-Aware NMS $\to$ MIL (1-seed) & 0.8852 ($-0.0092$) & 0.8448 ($-0.52$ pp) \\
YOLO-1D-Plain (Clean, 3-seed) & 0.9074 ($-0.0035$) & 0.6335 ($-0.0053$) & Conf.-Prior $\to$ MIL (1-seed) & 0.8994 ($-0.0066$) & 0.8289 ($-0.61$ pp) \\
\textbf{YOLO-1D-Res (Clean, 3-seed)} & 0.9037 ($-0.0041$) & 0.6322 ($-0.0076$) & \textbf{YOLO-1D-Res Cascade (3-seed)} & 0.8788 ($-0.0057$) & 0.7791 ($-1.76$ pp) \\
2D-MelSegRes (Unw., 3-seed) & 0.8427 ($-0.0064$) & 0.5119 ($-0.0096$) & \textbf{YOLO-1D-Res + Prior (3-seed)} & 0.8854 ($-0.0043$) & 0.7873 ($+3.90$ pp) \\
\textbf{2D-MelRes-YOLO (3-seed)} & 0.9202 ($-0.0016$) & 0.6449 ($-0.0029$) & Unmasked Random MIL (3-seed) & 0.7661 ($-0.0179$) & 0.6159 ($-3.25$ pp) \\
\bottomrule
\end{tabular*}
\vspace{3pt}
\begin{tabular*}{\textwidth}{@{\extracolsep{\fill}}llcccccc@{}}
\toprule
\multicolumn{8}{@{}l}{\textbf{Part B: PhysioNet/CinC 2016 Per-Center Breakdown, 6-Center Equal-Weight Macro-Average \& Subset~E Exclusion\tnote{b}}} \\
\midrule
Subset & Sensor \& Center (Liu et al.~\cite{liu2016open}) & Recs.\ (Win/Int/Tot)\tnote{c} & Windows & Adap.-HSMM & \textbf{YOLO-1D-Res} (Swap) & Seg W/U $@0.75$ & \textbf{2D-MelRes-YOLO} (Swap) \\
\midrule
Subset A & Welch Allyn Meditron (MIT, MITHSDB) & 392 / 392 / 409 & 5,730 & 0.1608/0.0674 & 0.6427/0.4807 (30.6\%) & 0.3570 / 0.5038 & \textbf{0.7935/0.5909} (18.4\%) \\
Subset B & 3M Littmann E4000 (Aalborg Univ., AADHSDB) & 366 / 368 / 490 & 1,080 & 0.0917/0.0354 & 0.4532/0.3294 (39.6\%) & 0.4034 / 0.4172 & \textbf{0.6962/0.5086} (19.6\%) \\
Subset C & AUDIOSCOPE (Aristotle Univ., AUTHHSDB) & 27 / 27 / 31 & 658 & 0.1497/0.0442 & 0.5178/0.3313 (32.0\%) & 0.2813 / 0.3689 & \textbf{0.6793/0.4372} (14.1\%) \\
Subset D & Infral Piezo (Univ.\ of Haute Alsace, UHAHSDB) & 52 / 52 / 55 & 281 & 0.1321/0.0562 & 0.5423/0.3813 (39.0\%) & 0.3948 / 0.5134 & \textbf{0.7973/0.5612} (17.8\%) \\
Subset E & MLT201 / 3M 3200 (K.\,N.\ Toosi \& DLUT) & 1,918 / 1,926 / 2,054 & 18,949 & 0.4889/0.2804 & 0.6550/0.5054 (32.3\%) & 0.3995 / 0.5901 & \textbf{0.8873/0.6734} (7.6\%) \\
Subset F & JABES Electronic (Shiraz Univ., SUAHSDB) & 108 / 108 / 114 & 1,463 & 0.2356/0.0855 & 0.3403/0.1959 (43.7\%) & 0.1601 / 0.2161 & \textbf{0.5927/0.3374} (17.3\%) \\
\cmidrule(lr){1-8}
\textbf{6-Ctr.\ Macro} & \textbf{Equal-Weight Mean Across Subsets A--F} & --- & --- & \textbf{0.2098/0.0949} & \textbf{0.5252/0.3707} (36.2\%) & \textbf{0.3327 / 0.4349} & \textbf{0.7410/0.5181} (15.8\%) \\
\textbf{Excl.\ E} & \textbf{Pooled Subsets A, B, C, D, and F} & \textbf{945 contrib.} & \textbf{9,212} & \textbf{0.1539/0.0629} & \textbf{0.5405/0.3865} (34.0\%) & \textbf{0.3232 / 0.4349} & \textbf{0.7365/0.5258} (18.1\%) \\
\textbf{All Pooled} & \textbf{All Six Multi-Center Databases} & \textbf{2,863 / 2,873 / 3,153} & \textbf{28,161} & \textbf{0.3853/0.2086} & \textbf{0.6196/0.4692} (32.8\%) & \textbf{0.3773 / 0.5409} & \textbf{0.8461/0.6303} (10.6\%) \\
\bottomrule
\end{tabular*}
\begin{tablenotes}[flushleft]
\scriptsize
\item[a] Connected-component graph audit of repeat-visit subject links identifies 70 repeat pairs (872 unique subjects across 942 visit records), removing 14 detection and 10 murmur training--validation overlaps as well as 17 detection and 15 murmur test overlaps.
\item[b] Adap.-HSMM, YOLO-1D-Res (Clean), and 2D-MelRes-YOLO columns list $\text{mAP}@0.5/\text{mAP}@0.75$. External threshold-sweep maximum $F_1@0.5/@0.75$ reaches $0.8259/0.6969$ for 2D-MelRes-YOLO (vs.\ frozen $0.8250/0.6967$, recall $82.6\%$) and $0.6392/0.5518$ for YOLO-1D-Res (vs.\ frozen $0.6109/0.5433$, recall $61.3\%$). Simulated $52.50\%$ partial-span masking across 2,753 fully annotated CinC 2016 recordings (27,427 windows) lowers naive full-window $\text{mAP}@0.5$ from $0.8396$ to $0.4911$ on 2D-MelRes-YOLO ($0.5724\to 0.3327$ on YOLO-1D-Res), with $95.8\%$ ($79.7\%$ same-class) and $94.7\%$ ($59.0\%$ same-class) of unannotated-span detections matching true hidden beats and strict-union filtering recovering $0.8468$ and $0.5752$.
\item[c] Win/Int/Tot: recordings contributing $\ge 1$ valid $4.0\text{ s}$ window ($2{,}863$) / interpretable recordings ($2{,}873$, excluding 280 pure noisy files) / total audited files ($3{,}153$). Both recording-cluster ($2{,}863$) and best-available subject-cluster ($2{,}262$) bootstraps yield $p<0.001$ across all primary contrasts.
\end{tablenotes}
\end{threeparttable}
\end{table*}

\begin{table*}[tp]
\centering
\begin{threeparttable}
\caption{Supplementary $2\times 6$ ablation of cross-window deduplication and rhythm sequence post-processing alongside boundary-confidence log-prior probes on the 109-subject cohort (validation $\tau^*$ locked on 118 subjects; non-empty bag pooling) and 125-visit retrospective split.}
\label{tab:postproc_ablation}
\scriptsize
\setlength{\tabcolsep}{1.4pt}
\renewcommand{\arraystretch}{1.14}
\begin{tabular*}{\textwidth}{@{\extracolsep{\fill}}llccccccccc@{}}
\toprule
Deduplication & Sequence Post-Processing & Boxes & Sys. & Empty\tnote{a} & Val.\ $\tau^*$ & Subj.\ AUC & Se./Sp. & Subj.\ BAcc & Retro.\ AUC & $\Delta\text{AUC}$ $[95\%\text{ CI}]$ ($p$)\tnote{b} \\
\midrule
\multicolumn{11}{@{}l}{\textit{Part A: $2\times 6$ Unweighted Systolic Interval Derivation Grid (Fixed Reference Detector $\to$ MurmurMIL)}} \\
Cross-Class & None (Raw Deduplicated) & 73.6 & 31.5 & 177 (4.1\%) & 0.90 & 0.8579 & 0.78/0.83 & 0.8041 & 0.8684 & $-0.0273$ $[-0.1039,\, +0.0284]$ ($0.443$) \\
Cross-Class & Isolated-Beat Removal ($>2T_{\text{med}}$) & 71.8 & 29.6 & 535 (12.5\%) & 0.90 & 0.8311 & 0.74/0.88 & 0.8114 & 0.8416 & $-0.0541$ $[-0.1698,\, +0.0348]$ ($0.312$) \\
Cross-Class & Rhythm Score Down-Weighting ($0.5\times$) & 73.6 & 31.5 & 177 (4.1\%) & 0.90 & 0.8579 & 0.78/0.83 & 0.8041 & 0.8684 & $-0.0273$ $[-0.1039,\, +0.0284]$ ($0.443$) \\
Cross-Class & Isolated Removal $+$ Down-Weighting & 71.8 & 29.6 & 535 (12.5\%) & 0.90 & 0.8311 & 0.74/0.88 & 0.8114 & 0.8416 & $-0.0541$ $[-0.1698,\, +0.0348]$ ($0.312$) \\
Cross-Class & Strict Alternation Pruning & 56.9 & 26.6 & 202 (4.7\%) & 0.96 & 0.8554 & 0.52/0.98 & 0.7492 & 0.8632 & $-0.0298$ $[-0.1209,\, +0.0371]$ ($0.503$) \\
Cross-Class & Isolated Removal $+$ Alternation Pruning & 54.3 & 25.0 & 555 (12.9\%) & 0.90 & 0.8407 & 0.70/0.91 & 0.8013 & 0.8472 & $-0.0445$ $[-0.1557,\, +0.0394]$ ($0.400$) \\
\cmidrule(lr){1-11}
\textbf{Class-Aware NMS} & \textbf{None (Primary Default)} & 92.5 & 40.8 & 62 (1.4\%) & 0.90 & 0.8852 & 0.78/0.91 & 0.8448 & 0.8944 & Reference (\textbf{Class-Aware NMS}) \\
\textbf{Class-Aware NMS} & Isolated-Beat Removal ($>2T_{\text{med}}$) & 91.5 & 40.0 & 183 (4.3\%) & 0.91 & 0.8478 & 0.70/0.90 & 0.7955 & 0.8612 & $-0.0374$ $[-0.1044,\, +0.0047]$ ($0.129$) \\
\textbf{Class-Aware NMS} & Rhythm Score Down-Weighting ($0.5\times$) & 92.5 & 40.8 & 62 (1.4\%) & 0.90 & 0.8852 & 0.78/0.91 & 0.8448 & 0.8944 & $+0.0000$ $[+0.0000,\, +0.0000]$ ($1.000$) \\
\textbf{Class-Aware NMS} & Isolated Removal $+$ Down-Weighting & 91.5 & 40.0 & 183 (4.3\%) & 0.91 & 0.8478 & 0.70/0.90 & 0.7955 & 0.8612 & $-0.0374$ $[-0.1044,\, +0.0047]$ ($0.129$) \\
\textbf{Class-Aware NMS} & Strict Alternation Pruning & 68.7 & 33.1 & 77 (1.8\%) & 0.92 & 0.8766 & 0.65/0.91 & 0.7796 & 0.8840 & $-0.0086$ $[-0.0644,\, +0.0324]$ ($0.809$) \\
\textbf{Class-Aware NMS} & Isolated Removal $+$ Alternation Pruning & 67.5 & 32.4 & 202 (4.7\%) & 0.92 & 0.8352 & 0.65/0.90 & 0.7738 & 0.8480 & $-0.0500$ $[-0.1376,\, +0.0167]$ ($0.190$) \\
\cmidrule(lr){1-11}
\multicolumn{11}{@{}l}{\textit{Part B: Zero-Retraining Boundary-Confidence Log-Prior Probes (Injecting $c_k$ into Attention Logits)}} \\
\textbf{Class-Aware NMS} & None $+$ Attention Log-Prior ($\ln\sqrt{\nu_{\text{S1}}\nu_{\text{S2}}}$) & 92.5 & 40.8 & 62 (1.4\%) & 0.92 & 0.8984 & 0.70/0.92 & 0.8071 & 0.9052 & $+0.0132$ $[-0.0010,\, +0.0339]$ ($0.086$) \\
\textbf{Class-Aware NMS} & \textbf{Down-Wt.\ $+$ Log-Prior ($\ln\sqrt{\nu_{\text{S1}}\nu_{\text{S2}}}$)} & 92.5 & 40.8 & 62 (1.4\%) & 0.91 & \textbf{0.8994} & 0.74/0.92 & 0.8289 & \textbf{0.9060} & $+0.0142$ $[-0.0010,\, +0.0366]$ ($0.083$) \\
\textbf{Class-Aware NMS} & Down-Wt.\ $+$ Log-Prior ($\ln\min(\nu_{\text{S1}}, \nu_{\text{S2}})$) & 92.5 & 40.8 & 62 (1.4\%) & 0.91 & 0.8994 & 0.74/0.92 & 0.8289 & 0.9040 & $+0.0142$ $[-0.0036,\, +0.0392]$ ($0.157$) \\
Class-Aware NMS & Down-Wt.\ $+$ Prior $+$ Logit Scale ($c_k z_k$) & 92.5 & 40.8 & 62 (1.4\%) & 0.60 & 0.8832 & 0.74/0.87 & 0.8056 & 0.8860 & $-0.0020$ $[-0.0611,\, +0.0519]$ ($0.965$) \\
\bottomrule
\end{tabular*}
\begin{tablenotes}[flushleft]
\scriptsize
\item[a] Sliding test windows with $K_w=0$ valid systolic intervals, excluded from $\max_{w: K_w>0} z_w$ bag pooling; isolated-beat removal triples empty windows ($62 \to 183$) by discarding surviving S1/S2 anchors inside loud holosystolic murmurs.
\item[b] Paired 10,000-resample subject-cluster percentile bootstrap 95\% CIs and two-sided empirical $p$-values relative to Score-Sorted Class-Aware NMS without sequence filtering on the 109 subjects.
\end{tablenotes}
\end{threeparttable}
\end{table*}

\end{document}